\documentclass[12pt]{article}
\usepackage{amscd,amssymb,amsmath,latexsym,enumerate}
\usepackage[mathscr]{euscript}
\usepackage{mathrsfs}
\usepackage{epsfig}
\usepackage{fancybox}
\usepackage{verbatim}
\usepackage{tikz}
\usepackage{tikz-cd}
\usepackage{todonotes}
\usepackage{multicol}
\usepackage{graphicx}
\usepackage{mathtools}
\usepackage{amsthm}
\usepackage{placeins}

\usepackage{color}

\usepackage{xcolor}
\definecolor{MyBlue}{cmyk}{1,0.13,0,0.63}
\definecolor{MyGreen}{cmyk}{0.91,0,0.88,0.52}
\newcommand{\mylinkcolor}{MyBlue}
\newcommand{\mycitecolor}{MyGreen}
\newcommand{\myurlcolor}{black}

\usepackage{hyperref}
\hypersetup{%
  bookmarksnumbered=true,bookmarksopen=false,%
  plainpages=false,
  linktocpage=true,%
  colorlinks=true,breaklinks=true,%
  linkcolor=\mylinkcolor,citecolor=\mycitecolor,urlcolor=\myurlcolor,%
  pdfpagelayout=OneColumn,%
  pageanchor=true,%
}

\title{
Asymptotic spectra of singular block Toeplitz matrices 
}

\author{Lars Koekenbier, Hermann Schulz-Baldes
\\
\\
{\small Friedrich-Alexander-Universit\"at Erlangen-N\"urnberg}
\\
{\small Department Mathematik, Cauerstr.~11, D-91058 Erlangen, Germany}
}

\date{ }

\newtheorem{theorem}{Theorem}
\newtheorem{proposition}[theorem]{Proposition}
\newtheorem{lemma}[theorem]{Lemma}

\newtheorem{definition}[theorem]{Definition}
\newtheorem{example}[theorem]{Example}

\newcommand{\newmarkedtheorem}[1]{%
  \newenvironment{#1}
    {\pushQED{\qed}\renewcommand{\qedsymbol}{$\diamond$}\csname inner@#1\endcsname}
    {\popQED\csname endinner@#1\endcsname}%
  \newtheorem{inner@#1}%
}

\theoremstyle{definition}
\newmarkedtheorem{remark}[theorem]{Remark}

\newcommand{\CM}{{\mathbb C}}

\newcommand{\Ff}{{\cal F}}
\newcommand{\Gg}{{\cal G}}

\newcommand{\Tt}{{\cal T}}
\newcommand{\Rr}{{\cal R}}

\newcommand{\one}{{\bf 1}}

\newcommand{\spec}{\mbox{\rm spec}}

\newcommand{\Log}{{\rm Log}} 
 
\newcommand{\Ker}{{\rm Ker}} 
\newcommand{\Ran}{{\rm Ran}}

\newcommand{\rk}{{\rm rk}}

\begin{document}

\maketitle

\begin{abstract}
A block Toeplitz matrix is a tridiagonal matrix with block entries which are constant on the three diagonals. It is called singular if one of the two off-diagonal blocks is not invertible. The main result computes the asymptotic spectra of these matrices in terms of the eigenvalues of a reduced transfer matrix. The theoretical results are illustrated by numerics.

\vspace{.1cm}

\hfill Keywords: Toeplitz matrices, limit spectra, transfer matrix 


\end{abstract}

\section{Overview}
\label{sec-Intro}

A tridiagonal block Toeplitz matrix is an $NL\times NL$ matrix of the form
\begin{equation}
\label{eq-ToepIntro}
H_N 
\;=\; 
\begin{pmatrix}
V & T & & \\ 
R & V & \ddots & \\ 
& \ddots & \ddots & T \\ 
& & R & V 
\end{pmatrix} \;, 
\end{equation}
where the entries $R$, $T$ and $V$ are themselves complex-valued matrices of size $L$. This paper determines the asymptotic spectra of these matrices, more precisely the Hausdorff limit $\underset{N \to \infty}{\textnormal{H-lim}} \; \spec(H_N)$ of the spectra of the matrices $H_N$. The block Toeplitz matrix will be called singular if either $R$ or $T$ or both are not invertible. For the (non-singular) scalar case $L=1$, there is abundant literature on asymptotic spectra, {\it e.g.\@} \cite{SS,BS,BG,Nik}. The case $L>1$ was first addressed by Widom in a seminal paper \cite{Wid} which is heavily based on potential theoretic methods. This approach was further extended by Delveaux \cite{Del}. The present authors developed a novel approach to asymptotic spectra based on transfer matrices \cite{KS,KS2}. This approach breaks down in the singular case simply because the transfer matrices cannot be directly defined. This paper, based on the first named author's dissertation \cite{Koe}, proposes a remedy which allows to use the tools from \cite{KS,KS2}. 

\vspace{.2cm}

Before giving a rough description of the new ideas and results, let us stress that the singular case is of great relevance for applications. Indeed, it is easy to see \cite{KS} that any scalar banded Toeplitz matrix can be cast into a block Toeplitz form \eqref{eq-ToepIntro}. This can even be done if the diagonals are not constant, but merely periodic. However, when such a rewriting is done, the off-diagonal matrices $R$ and $T$ are often not invertible. A particular simple example is a scalar banded Toeplitz matrix with more non-vanishing diagonals above than below the main diagonal (or reversely).

\vspace{.2cm}

Let us provide an outline of the paper and state the main result. Consider the block Toeplitz matrix $H_N$ as given in \eqref{eq-ToepIntro} and suppose that the ranks $\rk(R)$ and $\rk(T)$ of $R$ and $T$ are not both equal to $L$.  Let then $\Delta_T, \Delta_R \in M_L(\mathbb{C})$ be such that for all complex $\varepsilon \neq 0$ small enough the two perturbed matrices 
\begin{equation}
\label{equ-DefinitionOfTepsilonAndRepsilon}
T_\varepsilon \;=\;T + \varepsilon \Delta_T
\qquad \text{and} \qquad 
R_\varepsilon \;=\;
R + \varepsilon \Delta_R \;, 
\end{equation}
are invertible. Such perturbations were already used in \cite[Theorem~6.2]{Wid} for the computation of the characteristic polynomial of $H_N$. Using these perturbed off-diagonal entries, one can define the transfer matrix exactly as in \cite{KS,KS2} by setting 
\begin{equation}
\label{eq-TransferPert}
\Tt_{\varepsilon}^E 
\;=\;
\begin{pmatrix} (E \one_L - V) T_{\varepsilon}^{-1} & - R_{\varepsilon} \\ T_{\varepsilon}^{-1} & 0 \end{pmatrix} \;. 
\end{equation}
The complex eigenvalues of $\Tt_{\varepsilon}^E $, ordered by their modulus, will be denoted by $z_i(E,\varepsilon)$. For small, non-zero $\varepsilon$, the results of \cite{KS} directly apply, but one then has to control the dependence of $z_i(E,\varepsilon)$ and the associated Riesz projections on both $E$ and $\varepsilon$. This is achieved by appealing to analytic perturbation theory and basic properties of analytic functions. A first fact, proved in Section~\ref{sec-ReducedTransferMatrix}, is that there are two integers $q\leq\rk(R)$ and $p\leq\rk(T)$ such that as $\varepsilon \to 0$ the smallest $L-q$ of these eigenvalues converge to $0$ and the largest $L-p$ eigenvalues diverge, and that the $2L-(L-q)-(L-p)=q+p$ middle eigenvalues converge to finite, non-zero numbers $z_{L-q+1}(E),\ldots,z_{L+p}(E)$, still ordered by the modulus. We expect (but did not prove) that one generically has $q=\rk(R)$ and $p=\rk(T)$. Then introduce the set of complex energies where the middle two numbers have the same modulus
\begin{equation}
\label{eq-LambdaDef}
\Lambda
\;=\;
\big\{E\in\CM\,:\,|z_L(E)|=|z_{L+1}(E)|\big\}
\;.
\end{equation}
Typically, this a set of  codimension $1$ and consists of a collection of analytic arcs. The asymptotic spectrum essentially consists of $\Lambda$, hereafter also called the continuous asymptotic spectrum, and a discrete set $\Gamma$ described in Definition~\ref{def-LambdaAndFForNonInvertibleCase} below. 

\begin{theorem}
\label{the-LimitSpectrumIntro}
Suppose that a number of technical conditions are satisfied, see {\rm Theorem~\ref{the-LimitSpectrumNonInvertible00V}} for a detailed description. Then
\[
\underset{N \to \infty}{\textnormal{H-lim}} \; \spec(H_N) 
\;=\; 
\Lambda_{} \cup \Gamma_{} \;, 
\]
where the limit in question is the Hausdorff limit of closed subsets of $\mathbb{C}$. 
\end{theorem}

Let us add a few comments. First of all, the technical conditions are indeed lengthy to spell out (this was already the case in Widom's work). Theorem \ref{the-LimitSpectrumNonInvertible00V} states them in full detail. However, for the case of invertible $R$ and $T$ it was proved in \cite{Koe, KS2} that most of these conditions hold for Lebesgue almost all $R$ and $T$. While not addressed in this work, we expect the techniques from \cite{Koe, KS2} to lead to similar statements for sets of matrices with $R$ and $T$ with a given rank. Second of all, it will be shown as in \cite{KS2} that Hausdorff limit coincides with the Kuratowski-Painlev\'e limit. Finally, \cite{Koe} shows that it is possible to combine the techniques of this paper with those of \cite{KS2} to also deal with locally perturbed Toeplitz matrices with off-diagonal entries as well as the partially periodized versions. 

\vspace{.2cm}

The next section illustrates Theorem~\ref{the-LimitSpectrumIntro} with numerics. The remainder of the paper is dedicated to a proof of the result. 

\vspace{.2cm}

 \noindent {\bf Acknowledgement:}  AI was not used at any stage of the preparation of this manuscript. This work was supported by the DFG grant SCHU 1358/8-1. The authors declare that the data supporting the findings of this study are available within the paper.

\section{Numerical illustrations}
\label{sec-Numerics}

For the illustration of Theorem~\ref{the-LimitSpectrumIntro}, this section shows plots of a numerical computation of the spectrum of $H_N$ for some suitable large value of $N$, and compares them with the the sets $\Lambda$ and $\Gamma$ which are computed independently, by a numeric method described next. While it is easy to compute $\Lambda$ using its definition \eqref{eq-LambdaDef}, the set $\Gamma$ given in Definition~\ref{def-LambdaAndFForNonInvertibleCase} is not easily computable if $R$ or $T$ are not invertible because it requires to determine limits of Riesz projections. Therefore one rather perturbs $R$ and $T$ to $R_\epsilon$ and $T_\epsilon$ as in \eqref{equ-DefinitionOfTepsilonAndRepsilon} with perturbations $\Delta_R$ and $\Delta_T$ chosen such that $R_\varepsilon$ and $T_\varepsilon$ have simple spectrum for all $\varepsilon \neq 0$ small enough, and then computes $\Lambda_\varepsilon$ and  $\Gamma_\varepsilon$ just as in \cite{KS}. More precisely, one discretizes the energy plane and computes the spectrum of the transfer matrix $\Tt^E_\varepsilon$ and then $\Lambda_\varepsilon$ is as in \eqref{eq-LambdaDef} the set of those $E$ for which the two middle eigenvalues have the same modulus (up to errors). In the same time one can compute a set $\Ff_\varepsilon\subset\Lambda_\varepsilon$ of those $E$ are equal (up to errors), so not merely of same modulus. This set corresponds to Jordan blocks of $\Tt^E_\varepsilon$, and they occur, as visible in the figures below, at the end points of $\Lambda_\varepsilon$ (see Remark 22 in \cite{KS}). Furthermore, one computes the Riesz projection of the smallest $L$ eigenvalues of $\Tt^E_\varepsilon$ and takes the determinant of the lower right entry of size $L\times L$. If this vanishes (again up to errors), the point $E$ belongs to $\Gamma_\varepsilon$. As the sets $\Lambda_\varepsilon$, $\Gamma_\varepsilon$ and $\Ff_\varepsilon$ are upper semi-continuous in $\varepsilon$ in the sense of \cite{AF}, they usually approximate $\Lambda$, $\Gamma$ and $\Ff$ well for $\varepsilon$ sufficiently small.  Lemma~24 in \cite{KS} ensures that $\Ff_\varepsilon$ is finite. 

\vspace{.2cm}

\begin{figure}[!htbp]
\centering
\includegraphics[width=0.42\textwidth]{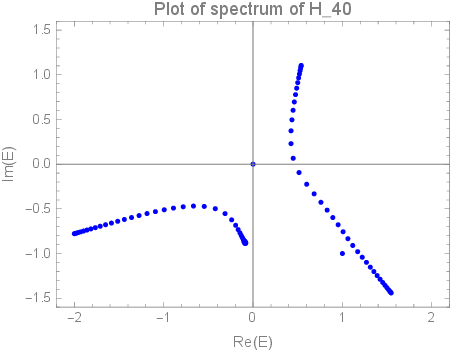}
\hspace{0.5cm}
\includegraphics[width=0.42\textwidth]{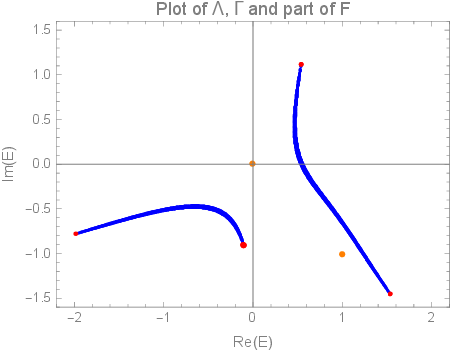}
\caption{\sl On the left, the spectrum of $H_N$ is shown for $N=40$ with parameters given in \eqref{equ-ParametersOpenL=2}. On the right, the sets $\Lambda_\varepsilon$, $\Gamma_\varepsilon$ and $\Ff_\varepsilon$ are drawn in blue, orange and red respectively. Here $\varepsilon = 0.01$ and the perturbations are given by \eqref{equ-ParametersPerturbationsOpenL=2}. 
}
\label{fig-OpenL=2}
\end{figure}

\begin{figure}[!htbp]
\centering
\includegraphics[width=0.6\textwidth]{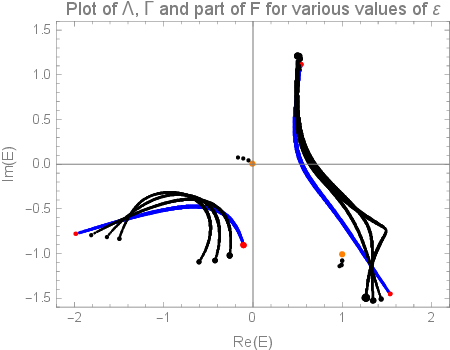}
\caption{\sl 
For the same example as in {\rm Figure~\ref{fig-OpenL=2}}, the black curves show $\Lambda_\varepsilon$, $\Gamma_\varepsilon$ and $\Ff_\varepsilon$ for $\varepsilon = 0.1$, $\varepsilon = 0.2$ and $\varepsilon = 0.3$. 
}
\label{fig-OpenL=2DifferentEps}
\end{figure}

Let us now proceed with the numerical examples. In the first one, 
\begin{equation}
\label{equ-ParametersOpenL=2}
T = \begin{pmatrix} 0 & 0 \\ 1 + \imath & 0 \end{pmatrix} \;, \qquad 
V = \begin{pmatrix} -1 & 1 \\ -1 & 1 - \imath  \end{pmatrix} \;, \qquad 
R = \begin{pmatrix} -1 & 1 \\ 0 & 0 \end{pmatrix} 
\end{equation}
with perturbations 
\begin{equation}
\label{equ-ParametersPerturbationsOpenL=2}
\Delta_T = \begin{pmatrix} 1 & 0 \\ 0 & 2 \end{pmatrix} 
\qquad \text{and} \qquad 
\Delta_R = \begin{pmatrix} 1 & 0 \\ 0 & 1 \end{pmatrix} \;. 
\end{equation}
Note that $T$ and $R$ are not invertible, so the perturbations $\Delta_T$ and $\Delta_R$ are indeed necessary. The left plot of Figure~\ref{fig-OpenL=2} shows the spectrum of $H_N$ for $N=40$, the right one the sets $\Lambda_\varepsilon$, $\Gamma_\varepsilon$ and $\Ff_\varepsilon$  for $\varepsilon = 0.01$. There is clearly a  very good agreement between the two plots, thus demonstrating Theorem \ref{the-LimitSpectrumIntro}. Figure~\ref{fig-OpenL=2DifferentEps} shows the evolution of the sets $\Lambda_\varepsilon$, $\Gamma_\varepsilon$ and $\Ff_\varepsilon$ for varying $\varepsilon$. It shows the convergence of these sets, but also that particularly small $\varepsilon$ are necessary to obtain acceptable predictions.

\vspace{.2cm}

\begin{figure}[!htbp]
\centering
\includegraphics[width=0.42\textwidth]{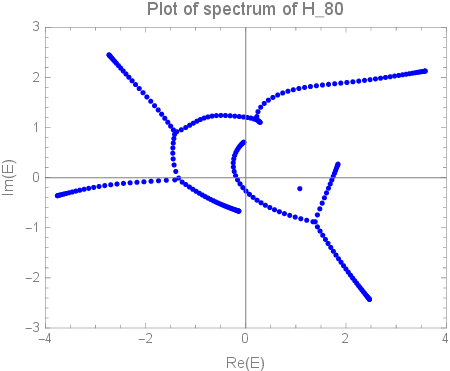}
\hspace{0.5cm}
\includegraphics[width=0.42\textwidth]{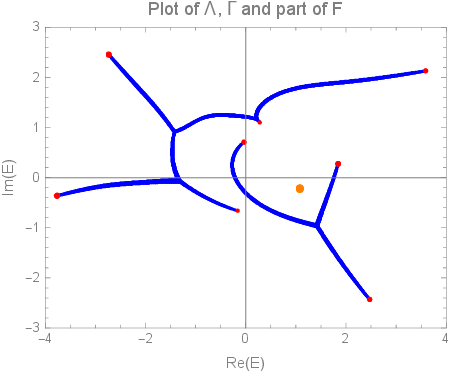}
\caption{\sl Same plots and colors as {\rm Figure~\ref{fig-OpenL=2}} for $H_N$ built from \eqref{equ-ParametersL=3} with $N=80$ and $\varepsilon = 0.001$.
}
\label{fig-L=3}
\end{figure}

The next example is constructed from
\begin{equation}
\label{equ-ParametersL=3}
T = \begin{pmatrix} 1 & 0 & 0 \\ 0 & 1 & 1 \\ 0 & 1 & 1 \end{pmatrix} \;, \qquad 
V = \begin{pmatrix} \frac{1}{5} & -1 & 0 \\ -1 & \frac{-3}{10} & 0 \\ 1 & -1 & \frac{1}{5} + \imath  \end{pmatrix} \;, \qquad 
R = \begin{pmatrix} 1 & -1 & \imath  \\ 1 & -\imath  & 0 \\ 3 & 0 & 1 \end{pmatrix} 
\end{equation}
and perturbations 
\begin{equation}
\label{equ-ParametersPerturbationsL=3}
\Delta_T = \begin{pmatrix} 1 & 0 & 0 \\ 0 & \frac{5}{2} & \frac{1}{2} \\ 0 & \frac{1}{2} & \frac{5}{2} \end{pmatrix} 
\qquad \text{and} \qquad 
\Delta_R = 0 \;. 
\end{equation}
Note that $R$ is invertible, but $T$ is not, necessitating the perturbation $\Delta_T$. Now $T_\varepsilon$ is invertible for all $\varepsilon \neq 0$ small enough. The first plot of Figure~\ref{fig-L=3} shows the spectrum of $H_N$ with $N=80$, and the right plots again the sets $\Lambda_\varepsilon$, $\Gamma_\varepsilon$ and part of $\Ff_\varepsilon$ with $\varepsilon = 0.001$. Again the plots align very nicely, exemplifying Theorem~\ref{the-LimitSpectrumIntro}. 

\begin{figure}[!htbp]
\centering
\includegraphics[width=0.42\textwidth]{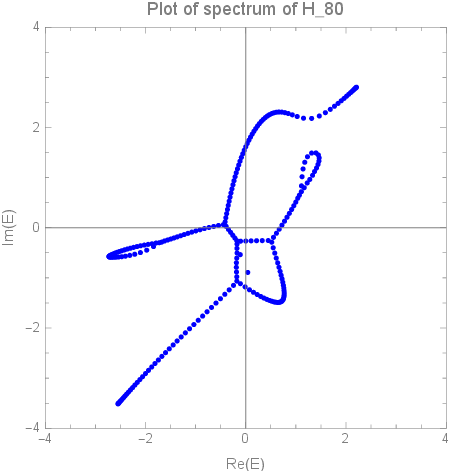}
\hspace{0.5cm}
\includegraphics[width=0.42\textwidth]{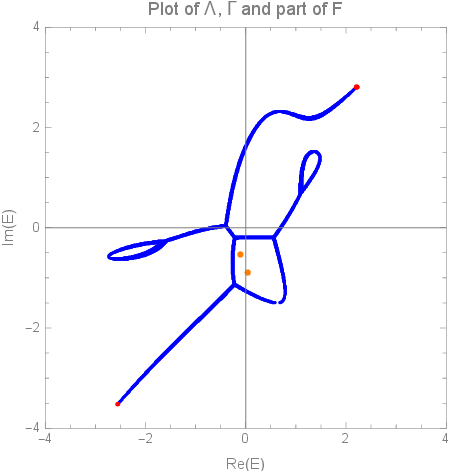}
\caption{\sl 
Same plots and colors as {\rm Figure~\ref{fig-OpenL=2}} for $H_N$ built from \eqref{equ-ParametersL=3Circle}  and \eqref{equ-ParametersPerturbationsL=3Circle} with $N=80$ and $\varepsilon = 0.0005$.
}
\label{fig-L=3Circle}
\end{figure}

\vspace{.2cm}

Figure~\ref{fig-L=3Circle} shows the final example, for the parameter values 
\begin{equation}
\label{equ-ParametersL=3Circle}
T = \begin{pmatrix} \imath  & -\imath  & 0 \\ \frac{1}{10} & \imath  & 0 \\ 0 & -\imath  & \imath  \end{pmatrix} \;, \qquad 
V = \begin{pmatrix} \frac{-\imath }{2} & 0 & \imath  \\ 0 & \frac{-\imath }{2} & 0 \\ \imath  & 0 & \frac{-2+\imath }{2} \end{pmatrix} \;, \qquad 
R = \begin{pmatrix} 3 & 0 & 0 \\ -1 & -1 & -1 \\ 0 & 1 & 1 \end{pmatrix} 
\end{equation}
and perturbations 
\begin{equation}
\label{equ-ParametersPerturbationsL=3Circle}
\Delta_T = 0 
\qquad \text{and} \qquad 
\Delta_R = \begin{pmatrix} 3 & 0 & 0 \\ 0 & 3 & 0 \\ 1 & 3 & 6 \end{pmatrix} \;. 
\end{equation}
Here $T$ is invertible, but $R$ is not, necessitating the perturbation $\Delta_R$ to assure that $R_\varepsilon$ is invertible for all $\varepsilon \neq 0$ small enough. Figure~\ref{fig-L=3Circle} shows the numerical results. The remarkable feature of this example is that  the limit spectrum of the $H_N$ contains three loops. The occurrence of loops in the limit spectra of matrices of the type of $H_N$ is thus possible, but does not seem generic. 

\FloatBarrier

\section{Computation of the asymptotic spectrum}
\label{sec-PeriodicCase}

In this section the asymptotic spectra of the matrices $H_N$ will be computed. In order to do this, first the eigenvalues of the matrix $\Tt^E_{\varepsilon}$ are studied and used to define sets of exceptional points. Next an associated reduced transfer matrix is constructed and its spectral properties are then used to calculate the asymptotic spectrum of the matrices $H_N$. 

\subsection{The zeros of the characteristic polynomial}
\label{sec-ZeroCharPol}

The characteristic polynomial of $\Tt_{\varepsilon}^E$, see \eqref{eq-TransferPert}, is 
\begin{equation}
\label{equ-DefinitionOffandfbreve}
\chi_{\Tt_{\varepsilon}^E} (z) = {\det}_L(T_\varepsilon)^{-1} {\det}_L( z^2 T_\varepsilon + z (V-E \one_L) + R_\varepsilon ) \;. 
\end{equation}
Hence it is natural to introduce the function 
$$
f^{E,\varepsilon}(z) \coloneqq {\det}_L( z^2 T_\varepsilon + z (V - E \one_L) + R_\varepsilon )
\;,
$$ 
which is polynomial in all three variables $z$, $E$ and $\varepsilon$. We will write the Taylor series of $f^{E,\varepsilon}$ in $z$ as
\[
f^{E,\varepsilon}(z) = \sum_{n=0}^{2L} f_n(E,\varepsilon) z^n \;. 
\]
Furthermore, of crucial importance will the limit objects at $\varepsilon=0$, which are denoted by
$$
f^E \coloneqq f^{E,0}
\;,
\qquad
f_n(E) \coloneqq f_n(E,0) \;. 
$$ 
The zeros of $f^{E,\varepsilon}$ are the eigenvalues of $\Tt_{\varepsilon}^E$ which are all finite for $\varepsilon \neq 0$ small enough. We will denote the zeros of $f^{E,\varepsilon}$ lying in the Riemann sphere $\CM_\infty$ by $z_i(E,\varepsilon)$ with $i=1,\ldots,2L$, thus always counted with multiplicity. Similarly as for the function $f^{E,\varepsilon}$ we introduce the shorthand 
\[
z_i(E) \coloneqq z_i(E,0) \;. 
\]
For some values of $(E,\varepsilon)$, the zeros may coincide. It is nicely explained in the extended appendix in \cite{Bau} that each $z_i(E,\varepsilon)$ is a branch of an algebroid function in $E$ and $\varepsilon$ separately. In particular they thus have a Puiseux expansion in $E$ and $\varepsilon$ separately. In order to make use of these analyticity properties two ways to label the zeros $z_i(E,\varepsilon)$ are introduced. 

\begin{definition}
\label{def-LabellingByModulus}
A labelling by modulus of the zeros $z_i(E,\varepsilon)$, $i=1,\ldots,2L$, of $f^{E, \varepsilon}$ is a labelling such that 
\[
|z_i(E, \varepsilon)| \, \leq \, |z_{i+1}(E, \varepsilon)|  
\qquad 
\text{ for all } 1 \leq i \leq 2L-1 
\text{ and all } E, \varepsilon \in \mathbb{C}_\infty \;. 
\]
Similarly the zeros $z_i(E) = z_i(E,0)$, $i=1,\ldots,2L$, of $f^{E}$ are said to be labelled by modulus if the analogous condition holds. 
\end{definition}

\begin{definition}
\label{def-AnalyticLabelling}
Fix $(E_0,\varepsilon_0) \in \CM_\infty^2$. An analytic labelling of zeros $z_i(E,\varepsilon_0)$, $i=1,\ldots,2L$, at $(E_0,\varepsilon_0)$ w.r.t.\@ $E$ is a choice of labels $i$ and branch cut $\mathcal{C} \subset \CM_\infty$, such that
$$
|z_i(E_0, \varepsilon_0)| \, \leq \, |z_{i+1}(E_0, \varepsilon_0)|  \qquad \text{for all } 1 \leq i \leq 2L-1 
$$
and for all $i$ the functions $E \mapsto z_i(E,\varepsilon_0)$ are meromorphic on $\CM_\infty \setminus \mathcal{C}$ and one-sided continuous at the branch cut $\mathcal{C}$. 
The same holds for an analytic labelling of the $z_i(E_0, \varepsilon)$ w.r.t.\@ $\varepsilon$, just with the roles of $E$ and $\varepsilon$ interchanged. When considering an analytic labeling at $(E_0, 0)$ w.r.t.\@ $E$, the dependence on $\varepsilon$ drops out of the notation and will therefore also be called an analytic labelling of the zeros $z_i(E)$, $i = 1, \ldots, 2L$, of $f^E$ at $E_0$. 
\end{definition}

Note that, in contrast to a labelling by modulus, an analytic labelling only defines labels for fixed values of either $E$ or $\varepsilon$ and not for all $(E,\varepsilon) \in \CM_\infty^2$. Moreover, both labellings are not unique. Note, the degree of $f^{E,\varepsilon}$ can drop for certain values of $\varepsilon$, {\it e.g.\@} for $\varepsilon = 0$ when $T$ is not invertible. In such a case, Definitions~\ref{def-LabellingByModulus} and \ref{def-AnalyticLabelling} are to be understood as still considering $2L$ zeros, where now some of the zeros of $f^{E,\varepsilon}$ sit at infinity. Similarly to the case where $R$ and $T$ are invertible, some zeros of $f^E$ go to zero and some go to infinity as $E$ goes to infinity.

\begin{lemma}
\label{lem-ziEToInfinityLimit}
Choose an analytic labeling at infinity of the zeros $z_i(E)$ of $f^E$. Then $z_i(E) \to 0$ for all $i \leq L$ and $z_i(E) \to \infty$ for all $i > L$ as $E \to \infty$.
\end{lemma}

This is Corollary 5.2 in Delveaux \cite{Del} and a proof can also be found there. The next aim is to prove a lemma on the growth speed of some of the eigenvalues of $\Tt_{\varepsilon}^E$ as a function of $\varepsilon$. This is important for Widom's formula in the singular case. In the non-singular case the latter contains factors 
\[
Z_I(E) = {\det}_L (T) \prod_{i \in I} z_i(E) \;. 
\]
When used for the perturbed transfer matrix $\Tt_{\varepsilon}^E$, the factor ${\det}_L (T_\varepsilon)$ and the eigenvalues $z_i(E,\varepsilon)$ now also depend on $\varepsilon$. If $\varepsilon \to 0$ and $T$ is not invertible, then ${\det}_L (T_\varepsilon)$ will go to zero, but some of the eigenvalues of $\Tt_{\varepsilon}^E$ will go to infinity. To control the factors $Z_I(E,\varepsilon)$ in this limit, the growth speeds of ${\det}_L (T_\varepsilon)$ hence has to be compared with that of the products of eigenvalues of $\Tt_{\varepsilon}^E$. 

\begin{lemma}
\label{lem-GrowthBehaviourOfEigenvalues}
Let $\gamma \colon [0,1] \to \CM^2$ be continuous and write $\gamma(t) = (E_t, \varepsilon_t)$. Assume that $\varepsilon_t = 0$ if and only if $t=0$. Denote the degree of the polynomial $f^{E_0}$ by $d$. 
Let $z_i(E_t, \varepsilon_t)$ be the $2L$ zeros of $f^{E_t,\varepsilon_t}$ labelled such that they are continuous in $t$ and have increasing modulus at $t=0$, {\it i.e.}  
\[
|z_{i}(E_0, 0)| \leq |z_{i+1}(E_0,0)| 
\qquad \text{for all } 1 \leq i < 2L \;. 
\]
Then for any subset $I \subseteq \{ 1, 2, \dots, 2L \}$ the limit 
\[
\lim_{t \to 0} \, {\det}_L (T_{\varepsilon_t}) \prod_{i \in I} z_i(E_t, \varepsilon_t) 
\]
exists and is finite. In particular, provided that $f^{E_0} \neq 0$, 
$$
\lim_{t \to 0} \, (-1)^d \, {\det}_L (T_{\varepsilon_t}) \prod_{i > d} z_i(E_t, \varepsilon_t) = f_{d}(E_0) \neq 0 
\;.
$$
Moreover, for $I \not\supseteq\{d+1, d+2, \dots, 2L\}$, one has 
\[
\lim_{t \to 0} \, {\det}_L (T_{\varepsilon_t}) \prod_{i \in I} z_i(E_t, \varepsilon_t) = 0 \;. 
\]
\end{lemma}

\begin{proof}
Note that the coefficients $f_n(E,\varepsilon)$ in the expansion of $f^{E,\varepsilon} $ are polynomials in $E$ and $\varepsilon$, hence the set of zeros $z_i(E,\varepsilon)$ is continuous in $E$ and $\varepsilon$ and the obstruction for the individual functions $z_i$ to be chosen continuous is monodromy. Since the domain of $\gamma$ is $[0,1]$, this means that a labelling as in the lemma does indeed exist. 

\vspace{.1cm}

For all small, but non-zero $ \varepsilon$, the $2L$ zeros of the polynomial $f^{E, \varepsilon}$ are finite and non-zero, since $f_0(E,\varepsilon) = {\det}_L(R_\varepsilon) \neq 0$ and $f_{2L}(E,\varepsilon) = {\det}_L(T_\varepsilon) \neq 0$. Vieta's formula implies
\[
f_n(E,\varepsilon) = (-1)^n {\det}_L (T_\varepsilon) \sum_{|I| = 2L - n}  \prod_{i \in I} z_i(E, \varepsilon) \;. 
\]
Let us consider $f_d(E_t,\varepsilon_t)$. It is finite for all $t$ and its sum features the product $\prod_{i > d} z_i(E_t, \varepsilon_t)$. Since $f^{E_0}$ has $d' = 2L - d$ zeros at infinity, this term diverges faster than any other product of $d'$ zeros as $t \to 0$. It follows that the term $(-1)^d {\det}_L (T_{\varepsilon_t}) \prod_{i > d} z_i(E_t, \varepsilon_t)$ converges as $t$ goes to zero, since otherwise the coefficient $f_d(E_t,\varepsilon_t)$ would not have a finite limit as $t \to 0$. Hence
\[
\lim_{t \to 0} \, {\det}_L (T_{\varepsilon_t}) \prod_{i > d} z_i(E_t, \varepsilon_t) 
\]
exists and is finite. Since the zeros $z_i(E_t, \varepsilon_t)$ for $i>d$ are precisely those roots that diverge as $t$ goes to zero, any other product of zeros either converges or diverges slower as this product. It follows that 
\[
\lim_{t \to 0} \, {\det}_L (T_{\varepsilon_t}) \prod_{i \in I} z_i(E_t, \varepsilon_t)
\]
exists and is finite for all subsets $I$ and 
\[
\lim_{t \to 0} \, (-1)^d \, {\det}_L (T_{\varepsilon_t}) \prod_{i > d} z_i(E_t, \varepsilon_t) = f_d(E_0) \;, 
\]
which is non-zero if $f^{E_0} \neq 0$.  Let now $I$ be such that $\{d+1, d+2, \dots, 2L\} \not\subseteq I$, then
\[
\lim_{t \to 0} \, {\det}_L (T_{\varepsilon_t}) \prod_{i \in I} z_i(E_t, \varepsilon_t) 
=  \lim_{t \to 0} \, \frac{{\det}_L (T_{\varepsilon_t}) \prod_{i > d} z_i(E_t, \varepsilon_t)}{\prod_{i \in \{d+1, \dots, 2L\} \setminus I} z_i(E_t, \varepsilon_t)} \prod_{i \in I \setminus \{d+1, \dots, 2L\}} z_i(E_t, \varepsilon_t) \\ 
=  0 \;, 
\]
since the limits of the numerator and the factor outside the fraction exist and are finite and the denominator diverges. 
\end{proof}

\subsection{Sets of exceptional energies}
\label{sec-ExceptionalE}

This section introduces various sets of exceptional energies which will later on be used to characterise the analyticity properties of the eigenvalues and Riesz projections of $\Tt^E_{\varepsilon}$. Given $T$, $R$ and $V$ not all coefficients $f_n(E)$ need to be non-trivial, because $T$ and $R$ can be non-invertible. With this in mind, let us define for given $T$, $R$ and $V$ the numbers 
\[
p \coloneqq - L + \max \{ n \in \mathbb{Z} \colon f_n (\cdot, 0) \neq 0 \} 
\qquad \text{and} \qquad 
q \coloneqq L - \min \{ n \in \mathbb{Z} \colon f_n (\cdot, 0) \neq 0 \} \;.
\]
Then
\[
f^{E}(z) = \sum_{n=L-q}^{L+p} f_n(E) z^n \;. 
\]
Note that
\begin{equation}
\label{eq-pqIneq}
p \leq \mathrm{rk}(T)
\qquad \text{and} \qquad 
q \leq \mathrm{rk}(R) \;, 
\end{equation}
which follows immediately by considering the function $z \mapsto z^{-L} f^{E,\varepsilon}(z)$ and putting $T$ and $R$, respectively, in their Jordan normal form. 

\begin{example}
{\rm
Generically, one expects equalities in \eqref{eq-pqIneq}, but it is straightforward to produce an example where these are strict inequalities. Indeed, for $L=2$, choose
$$
R
\;=\;
\begin{pmatrix}
0 & 1 \\  0 & 0 
\end{pmatrix}
\,,
\qquad
V
\;=\;
\begin{pmatrix}
0 & 0 \\  v & 0 
\end{pmatrix}
\,,
\qquad
T
\;=\;
\begin{pmatrix}
0 & 0 \\  1 & 0 
\end{pmatrix}
\,,
$$
then $\det(z^2 T + z (V - E\one_2) + R) = z^2 (E^2 - 1) - vz$ so that $f_3(E) = 0$, $f_2(E) = E^2 - 1$, $f_1(E) = -v$. Hence for $v=0$ both inequalities are strict.
}
\hfill $\diamond$
\end{example}

Next let us define the following sets of exceptional energies 
\begin{align*}
\Gg \coloneqq & \; \{ E \in \mathbb{C} \colon f_n(E) = 0 \text{ for all } n \geq L \text{ or all } n \leq L \} \;, \\
\Gg_{\mathrm{top}} \coloneqq & \; \{ E \in \mathbb{C} \colon f_{L+p}(E) = 0 \} \;, \\
\Gg_{\mathrm{bot}} \coloneqq & \; \{ E \in \mathbb{C} \colon f_{L-q}(E) = 0 \} \;, 
\end{align*}
as well as 
\begin{align*}
\Ff \coloneqq & \; \{ E \in\mathbb{C} \colon \text{the finite, non-zero zeros of } f^{E} \text{ are not all simple} \} \cup \Gg_{\mathrm{top}} \cup \Gg_{\mathrm{bot}} 
\;. 
\end{align*}
Note that outside of $\Gg_{\mathrm{top}} \cup \Gg_{\mathrm{bot}}$ the number of finite and non-zero zeros of $f^E$ counted with multiplicity is constant. Outside of $\Gg$ the $L$'th and $(L+1)$'th zero of $f^E$, ordered by modulus, are finite and non-zero. If $T$ and $R$ are invertible, then $\Gg = \Gg_{\mathrm{top}} = \Gg_{\mathrm{bot}} = \emptyset$ and $\Ff$ reduces to the set of $E\in\CM$ for which $\Tt^E_0$ has a degenerate eigenvalue, namely to the set $\Ff$ used in \cite{KS}. This is also explained in Lemma~\ref{lem-ReducedTransferMatrix=TransferMatrixIfTandRareInvertible}. The following lemma collects some properties of these sets.

\begin{lemma}
\label{lem-GtopAndGbotAreFiniteAndGIsFiniteOrEverything}
The sets $\Gg_{\mathrm{top}}$, $\Gg_{\mathrm{bot}}$ and $\Gg$ are finite. Moreover, $\Gg \subseteq \Gg_{\mathrm{top}} \cup \Gg_{\mathrm{bot}}$ and $p, q \geq 0$. 
\end{lemma}
\begin{proof}
The sets $\Gg_{\mathrm{top}}$, $\Gg_{\mathrm{bot}}$ and $\Gg$ are given by zeros of polynomials in one variable, so they are either finite or equal to $\mathbb{C}$. Now, $\Gg_{\mathrm{top}}$, $\Gg_{\mathrm{bot}}$ are by definition given by the zeros of a non-zero polynomial, hence they are finite. However, note that also $f_L$ is a non-zero polynomial, because $f^E(z)$ viewed as a polynomial in $E$ always has as its leading term $(-1)^L z^L E^L$, so $\Gg$ is also finite and $p, q \geq 0$. The inclusion now follows from the definitions of $\Gg_{\mathrm{top}}$, $\Gg_{\mathrm{bot}}$ and $\Gg$. 
\end{proof} 

\begin{lemma}
\label{lem-FIsFiniteOrC}
$\Ff$ is either finite or $\Ff = \mathbb{C}$. 
\end{lemma}
\begin{proof}
Write $X \coloneqq \{ E \in\mathbb{C} \colon \text{the finite, non-zero zeros of } f^{E} \text{ are not all simple} \}$. Note that 
\[
\Ff = X \cup \Gg_{\mathrm{top}} \cup \Gg_{\mathrm{bot}} 
\]
and $\Gg_{\mathrm{top}}$ and $\Gg_{\mathrm{bot}}$ are finite by Lemma \ref{lem-GtopAndGbotAreFiniteAndGIsFiniteOrEverything}. The set $X$ is given by the zeros of the resultant of $z \mapsto z^{q-L} f^E(z)$ and its derivative seen as a function of $E$. Since the coefficients of $f^E(z)$ are polynomial in $E$, the resultant is a polynomial in $E$, hence $X$ is finite or equals $\mathbb{C}$. 
\end{proof} 

Note that Lemma \ref{lem-GrowthBehaviourOfEigenvalues} implies that 
\begin{equation}
\label{equ-fL+p}
f_{L+p}(E_0) = \lim_{t \to 0} \, (-1)^{L+p} \, {\det}_L (T_{\varepsilon_t}) \prod_{i > L+p} z_i(E_t, \varepsilon_t) \;, 
\end{equation}
where both the path $\gamma(t) = (E_t, \varepsilon_t)$ and the labelling of the zeros $z_i(E_t, \varepsilon_t)$ is chosen as in Lemma \ref{lem-GrowthBehaviourOfEigenvalues}. The lemma also leads to the following characterisation of the set $\Gg$. 

\begin{lemma}
\label{lem-CharacterisationOfG}
Let $\gamma \colon [0,1] \to \CM^2$ be continuous and write $\gamma(t) = (E_t, \varepsilon_t)$. Assume that $\varepsilon_t = 0$ if and only if $t=0$. Let $z_i(E_t, \varepsilon_t)$ be the $2L$ zeros of $f^{E_t,\varepsilon_t}$ labelled such that they are continuous in $t$ and have increasing modulus at $t=0$, {\it i.e.}  
\[
|z_{i}(E_0, 0)| \leq |z_{i+1}(E_0,0)| 
\qquad \text{for all } 1 \leq i < 2L \;. 
\]
Now, $E_0 \in \Gg$ if and only if 
\[
\lim_{t \to 0} \, {\det}_L (T_{\varepsilon_t}) \prod_{i \in I} z_i(E_t, \varepsilon_t) = 0
\]
for all subsets $I \subset \{ 1, 2, \dots, 2L \}$ of cardinality $L$. 
\end{lemma}
\begin{proof}
Let $d$ be the degree of $f^{E_0}$. This means that $d \leq L+p$, but there is no equality in general, since $d$ depends on $E_0$, but $p$ does not. Let now $E_0 \in \Gg$, then of the $2L$ zeros of $f^{E_0}$ there are either at least $L+1$ that are infinite or at least $L+1$ that are zero. In the first case, we thus have $\{d+1, d+2, \dots, 2L\} \not\subseteq I$ for all $I \subset \{1, 2, \ldots, 2L\}$ of cardinality $L$, since $d<L$. By Lemma \ref{lem-GrowthBehaviourOfEigenvalues}, it follows that $\lim_{t \to 0} \, {\det}_L (T_{\varepsilon_t}) \prod_{i \in I} z_i(E_t, \varepsilon_t) = 0$.  If on the other hand there are more than $L$ zeros of $f^{E_0}$ that are zero, then any choice of $L$ zeros must include a zero that is zero. Since $\lim_{t \to 0} \, {\det}_L (T_{\varepsilon_t}) \prod_{i \in I} z_i(E_t, \varepsilon_t)$ is finite for all $I \subseteq \{1, 2, \ldots, 2L\}$ by Lemma \ref{lem-GrowthBehaviourOfEigenvalues}, it also follows that $\lim_{t \to 0} \, {\det}_L (T_{\varepsilon_t}) \prod_{i \in I} z_i(E_t, \varepsilon_t) = 0$ in this case. 

\vspace{.1cm}

Suppose now that $\lim_{t \to 0} \, {\det}_L (T_{\varepsilon_t}) \prod_{i \in I} z_i(E_t, \varepsilon_t) = 0$ for all $I \subseteq \{ 1, 2, \dots, 2L \}$ of cardinality $L$. If $d<L$, then $E_0 \in \Gg$, so we suppose that $d \geq L$. Note that $E_0 \in \Gg$, if $f_n(E_0,0) = 0$ for all $n \leq L$. Now by Vieta's formula, 
\[
f_n(E_0,0) = (-1)^n \sum_{|I| = 2L - n} \lim_{t \to 0} {\det}_L (T_{\varepsilon_t}) \prod_{i \in I} z_i(E_t, \varepsilon_t) \;. 
\]
Note that these limits exist by Lemma \ref{lem-GrowthBehaviourOfEigenvalues}. For $n \leq L$ the sum runs over subsets $I$ with $|I| \geq L$. Since $d \geq L$, we have $d' = 2L - d \leq L$ zeros that diverge. It follows that for any such $I$, there exists a subset $I'\subset I$ such that $|I|=L+|I'|$ and for all $i \in I'$ the zeros $z_i(E_t,\varepsilon_t)$ do not diverge as $t \to 0$. One now has
\[
\lim_{t \to 0} {\det}_L (T_{\varepsilon_t}) \prod_{i \in I} z_i(E_t, \varepsilon_t)
= \lim_{t \to 0} {\det}_L (T_{\varepsilon_t}) \prod_{i \in I \setminus I'} z_i(E_t, \varepsilon_t)
\, \lim_{t \to 0} \prod_{i \in I'} z_i(E_t, \varepsilon_t)
= 0 
\]
by assumption, since $|I \setminus I'| = L$. Hence $f_n(E_0,0) = 0$ for all $n \leq L$, so $E_0 \in \Gg$. 
\end{proof}

\subsection{The reduced transfer matrix}
\label{sec-ReducedTransferMatrix}

This section is about the so-called reduced transfer matrix defined by 
\[
\Tt_{\mathrm{red}}^E \coloneqq \lim_{r \to \infty} \lim_{\varepsilon \to 0} \,
\biggl( \, \ointop_{r \mathbb{S}^1} \frac{dz}{2\pi \imath} \, z (z \one_{2L} - \Tt_{\varepsilon}^E)^{-1} - 
\ointop_{r^{-1} \mathbb{S}^1} \frac{dz}{2\pi \imath} \, z (z \one_{2L} - \Tt_{\varepsilon}^E)^{-1} \biggr) \;, 
\]
where the existence of the limits will be proved below. The object itself will not be used directly to compute the asymptotic spectrum of the $H_N$, but rather its eigenvalues and Riesz projections will be used. The reduced transfer matrix will, however, feature directly in Section \ref{sec-CharPol} in a formula for the characteristic polynomial of $H_N$ and this also justifies the terminology. The idea behind the definition of $\Tt_{\mathrm{red}}^E$ is that it is precisely $\Tt^E$ projected onto the eigenspaces associated to eigenvalues that don't go to infinity or zero as $\varepsilon$ goes to zero, {\it i.e.\@} any singular parts and non-trivial action onto the kernel get thrown away. Note that by construction the non-zero eigenvalues of $\Tt_{\mathrm{red}}^E$ are given by the finite and non-zero zeros $z_i(E)$ of $f^E$. We will denote the Riesz projection associated to a non-zero eigenvalue $z_i(E)$ by $\Rr_{\mathrm{red},i}^E$ and the Riesz projection onto the kernel by $\Rr_{\mathrm{red},\ker}^E$. Let us define two more idempotents
\[
\Rr_{\mathrm{red},0}^{E,\varepsilon} \coloneqq \hspace{-.4cm} \sum_{i \colon |z_i(E,\varepsilon)| \overset{\varepsilon \to 0}{\to} 0} \hspace{-.4cm}  \Rr_{i}^{E,\varepsilon} 
\qquad \text{and} \qquad 
\Rr_{\mathrm{red},\infty}^{E,\varepsilon} \coloneqq \hspace{-.4cm} \sum_{i \colon |z_i(E,\varepsilon)| \overset{\varepsilon \to 0}{\to} \infty} \hspace{-.4cm} \Rr_{i}^{E,\varepsilon} \;, 
\]
where $\Rr_{i}^{E,\varepsilon}$ is the Riesz projection of $\Tt^E_\varepsilon$ associated to eigenvalue $z_i(E,\varepsilon)$ with analytic labeling at $(E, 0)$ w.r.t.\@ $\varepsilon$ to define the sums. Note that these definitions do not, however, depend on the specific labelling chosen. Moreover, the idempotents are holomorphic in $\varepsilon$ on a neighbourhood of $\varepsilon = 0$ by analytic perturbation theory, since $\Tt_{\varepsilon}^E$ is meromorphic in $\varepsilon$. Furthermore, let us set 
\[
\Rr_{\mathrm{red},0}^E \coloneqq \lim_{\varepsilon \to 0} \Rr_{\mathrm{red},0}^{E,\varepsilon} 
\qquad \text{and} \qquad 
\Rr_{\mathrm{red},\infty}^E \coloneqq \lim_{\varepsilon \to 0} \Rr_{\mathrm{red},\infty}^{E,\varepsilon} \;. 
\]
These are again idempotents and by construction we find that $\Rr_{\mathrm{red},\ker}^E = \Rr_{\mathrm{red},0}^E + \Rr_{\mathrm{red},\infty}^E$. Let us now address the existence of the limits defining the reduced transfer matrix.
\begin{lemma}
\label{lem-ExistenceOfReducedTransferMatrix}
$\Tt_{\mathrm{red}}^E$ exists for all $E \in \mathbb{C} \setminus \Ff$. 
\end{lemma}
\begin{proof}
The zeros $z_i(E,\varepsilon)$ of $f^{E,\varepsilon}$ are algebroid functions of $\varepsilon$, so in particular continuous in $\varepsilon$. Consider now the Riesz projections $\Rr^{E,\varepsilon}_i$ of $\Tt_{\varepsilon}^E$. Since $\Tt_{\varepsilon}^E$ is meromorphic in $\varepsilon$, the idempotents $\Rr^{E,\varepsilon}_i$ associated to simple eigenvalues are holomorphic in $\varepsilon$ by analytic perturbation theory. Let now $E \in \mathbb{C} \setminus \Ff$. Then
\begin{align*}
\Tt_{\mathrm{red}}^E 
= & \; \lim_{\varepsilon \to 0} \, \Tt_{\varepsilon}^E (\one_{2L} - \Rr_{\mathrm{red},\infty}^{E,\varepsilon} - \Rr_{\mathrm{red},0}^{E,\varepsilon} ) \\ 
= & \; \lim_{\varepsilon \to 0} \, \hspace{-0.2cm} \sum_{i \colon 0<|z_i(E)|<\infty} \hspace{-0.4cm} z_i(E,\varepsilon) \, \Rr^{E,\varepsilon}_{i} \\ 
= & \; \hspace{-0.2cm} \sum_{i \colon 0<|z_i(E)|<\infty} \hspace{-0.4cm} z_i(E) \, \lim_{\varepsilon \to 0} \, \Rr^{E,\varepsilon}_{i} \;, 
\end{align*}
where an analytic labelling of the $z_i$ at $(E, 0)$ w.r.t.\@ $\varepsilon$ was used. The limits $\lim_{\varepsilon \to 0} \, \Rr^{E,\varepsilon}_{i}$ in the sum exist for $E \notin \Ff$, since then the eigenvalues associated to the $\Rr^{E,\varepsilon}_{i}$ in the sum are simple for all $\varepsilon$ small enough. 
\end{proof}

Unfortunately, for $E \in \Ff$ the reduced transfer matrix does in general not exist, since the Riesz projections $\Rr^{E,\varepsilon}_i$, associated to eigenvalues $z_i(E,\varepsilon)$ that converge to a non-simple eigenvalue as $\varepsilon \to 0$, can have a pole at $\varepsilon = 0$. Hence for these $E$ the $\varepsilon \to 0$ limit defining the reduced transfer matrix might not exist. The following result states some properties of the reduced transfer matrix. 

\begin{lemma}
\label{lem-ReducedTransferMatrix=TransferMatrixIfTandRareInvertible}
If $T$ and $R$ are invertible, then $\Tt_{\mathrm{red}}^E = \Tt^E_0$ for all $E \in \mathbb{C}$, $\Gg = \Gg_{\mathrm{top}} = \Gg_{\mathrm{bot}} = \emptyset$ and $\Ff$ is the set of $E$'s such that the spectrum of $\Tt_{\mathrm{red}}^E = \Tt^E_0$ is not simple. 
\end{lemma}
\begin{proof}
Since $T$ and $R$ are invertible, $\Tt_\varepsilon^E$ exists and is invertible for all $\varepsilon$ small enough and all $E$. One finds 
\begin{align*}
\Tt_{\mathrm{red}}^E 
= & \; \lim_{r \to \infty} \lim_{\varepsilon \to 0} \,
\Bigl( \, \ointop_{r \mathbb{S}^1} \frac{dz}{2\pi\imath } \cdot \frac{z}{z \one_{2L} - \Tt_{\varepsilon}^E } - 
\ointop_{r^{-1} \mathbb{S}^1} \frac{dz}{2\pi\imath } \cdot \frac{z}{z \one_{2L} - \Tt_{\varepsilon}^E } \Bigr) \\ 
= & \; \lim_{r \to \infty} \,
\Bigl( \, \ointop_{r \mathbb{S}^1} \frac{dz}{2\pi\imath } \cdot \frac{z}{z \one_{2L} - \Tt^E_0 } - 
\ointop_{r^{-1} \mathbb{S}^1} \frac{dz}{2\pi\imath } \cdot \frac{z}{z \one_{2L} - \Tt^E_0 } \Bigr) \\ 
= & \; \Tt^E_0 \;. 
\end{align*}
Note now that $f_{2L}(E) = {\det}_L(T) \neq 0$ and $f_{0}(E) = {\det}_L(R) \neq 0$, so that immediately follows $\Gg = \Gg_{\mathrm{top}} = \Gg_{\mathrm{bot}} = \emptyset$. By combining this with equation \eqref{equ-DefinitionOffandfbreve} it follows that $\Ff$ is given by the set of $E$'s such that the spectrum of $\Tt_{\mathrm{red}}^E = \Tt^E_0$ is not simple. 
\end{proof}

\begin{lemma}
All eigenvalues and associated Riesz projections of $\Tt_{\mathrm{red}}^E$ and the idempotents $\Rr_{\mathrm{red},0}^E$ and $\Rr_{\mathrm{red},\infty}^E$ are locally holomorphic in $E$ on $\mathbb{C} \setminus \Ff$. 
\end{lemma}

\begin{proof}
Let $E_0 \in \mathbb{C} \setminus \Ff_{}$. Since the expression $f^{E,\varepsilon}(z)$ is polynomial in $E$ and $\varepsilon$, it follows that its zeros form algebroid functions of the variables $E$ and $\varepsilon$ seperately. Moreover, since $E_0 \notin \Ff_{}$, the finite non-zero zeros of $f^{E,0}$ are simple, hence they are holomorphic in the variables $E$ and $\varepsilon$ separately at $E = E_0$ and $\varepsilon = 0$. By Hartogs' theorem ({\it e.g.\@}  Section~2.4 in \cite{Kra}) it follows that these zeros are holomorphic functions of $E$ and $\varepsilon$ jointly at $E = E_0$ and $\varepsilon = 0$. 

\vspace{.1cm}

Note now that the non-zero eigenvalues of $\Tt_{\mathrm{red}}^{E}$ are by construction the finite non-zero zeros of the function $f^{E,0}$. Since $E_0 \notin \Gg_{\mathrm{top}} \cup \Gg_{\mathrm{bot}} \subseteq \Ff_{}$, for all $E$ in a neighbourhood around $E_0$ the number of finite non-zero zeros of $f^{E,0}$ is constant as a function of $E$. It follows that all eigenvalues of $\Tt_{\mathrm{red}}^{E}$ are holomorphic in a neighbourhood around $E_0$ and thus locally holomorphic on $\mathbb{C} \setminus \Ff$. 

\vspace{.1cm}

Using $E_0 \notin \Ff_{}$, by the proof of Lemma \ref{lem-ExistenceOfReducedTransferMatrix} one has
\[
\Tt_{\mathrm{red}}^{E_0}  
= \hspace{-0.4cm} \sum_{0 < |z_i(E_0)| < \infty} \hspace{-0.4cm} z_i(E_0) \, \lim_{\varepsilon \to 0} \Rr^{E_0,\varepsilon}_{i} \;. 
\]
Hence the Riesz projections of $\Tt_{\mathrm{red}}^{E_0}$ associated to the non-zero eigenvalues are given by the limits $\Rr^{E_0}_{\mathrm{red},i} = \lim_{\varepsilon \to 0} \Rr^{E_0, \varepsilon}_{i}$. 
Now the entries of $\Tt_{\varepsilon}^E$ are polynomial in $E$ and rational functions in $\varepsilon$. By analytic perturbation theory it follows that the Riesz projections of $\Tt_{\varepsilon}^E$ associated to simple eigenvalues are holomorphic in the variables $E$ and $\varepsilon$ seperately, so by Hartogs' theorem also jointly. It follows that the limits $\Rr^{E}_{\mathrm{red},i} = \lim_{\varepsilon \to 0} \Rr^{E, \varepsilon}_{i}$ are well-defined and holomorphic as a function of $E$ around $E_0$. Moreover, the Riesz projection of $\Tt_{\mathrm{red}}^{E}$ associated to the kernel is thus also holomorphic in $E$ around $E_0$, since it is given by the identity minus all other Riesz projections, which as we now know are holomorphic at these points $E$, and $E_0 \notin \Gg_{\mathrm{top}} \cup \Gg_{\mathrm{bot}} \subseteq \Ff_{}$. Hence all Riesz projections are locally holomorphic on $\mathbb{C} \setminus \Ff_{}$.

\vspace{.1cm}

Let us now consider $\Rr_{\mathrm{red},0}^E$. By analytic perturbation theory the defining sum $\sum_i \Rr^{E, \varepsilon}_{i}$ of  $\Rr_{\mathrm{red},0}^E$ is holomorphic in $\varepsilon$ at $\varepsilon = 0$ and, since $E_0 \notin \Gg_{\mathrm{top}} \cup \Gg_{\mathrm{bot}}$, also holomorphic in $E$ at $E = E_0$. By Hartogs' theorem $\sum_{i : |z_i| \to 0} \Rr^{E, \varepsilon}_{i}$ is thus jointly holomorphic in $E$ and $\varepsilon$ around $E=E_0$ and $\varepsilon = 0$. It follows that $\Rr_{\mathrm{red},0}^E$ is holomorphic at $E_0$. Since also $\Rr^{E}_{\mathrm{red},\ker}$ is holomorphic, $\Rr^{E}_{\mathrm{red},\infty} = \Rr^{E}_{\mathrm{red},\ker} - \Rr^{E}_{\mathrm{red},0}$ is also holomorphic at $E_0$. We conclude that $\Rr_{\mathrm{red},0}^E$ and $\Rr^{E}_{\mathrm{red},\infty}$ are locally holomorphic as a function of $E$ on $\mathbb{C} \setminus \Ff_{}$.
\end{proof} 

Note that the eigenvalues and Riesz projections of $\Tt_{\mathrm{red}}^E$ can in general not be chosen to be globally holomorphic on $\mathbb{C} \setminus \Ff$, since they can have non-trivial monodromy around points in $\Ff$. They are thus only holomorphic on $\mathbb{C} \setminus (\Ff \cup \mathcal{C})$, where $\mathcal{C}$ is a choice of branch cut. 

\vspace{.2cm}

Next let us write $h(z) = zT + V + z^{-1}R$ and let $H \in B(\ell^2(\mathbb{Z}, \mathbb{C}^L))$ be the Laurent operator with symbol $h$. The spectrum of $H$ is as follows linked to $f^E$ and the reduced transfer matrix. 

\begin{lemma}
\label{lem-WindingNumberInTermsOfReducedTransferMatrix} 
The characteristic polynomial of $h(z)$ satisfies $\chi_{h(z)}(E) = z^{-L} f^E(z)$ for all $E, z \in \mathbb{C}$, and 
\[
\spec(H) = \bigcup_{z \in \mathbb{S}^1} \{ E \in \mathbb{C} \colon f^E(z) = 0 \} \;. 
\]
Moreover, if $E \in \mathbb{C} \setminus \Ff_{}$, then 
\[
\chi_{h(z)}(E) = z^{-L} f^E(z) \neq 0 \text{ for all } z \in \mathbb{S}^1 
\quad \Longleftrightarrow \quad 
\spec(\Tt_{\mathrm{red}}^E) \cap \mathbb{S}^1 = \emptyset \;. 
\]
\end{lemma}
\begin{proof}
By definition $\chi_{h(z)}(E) = {\det}_L (z T + V - E\one_L + z^{-1} R) = z^{-L} f^E(z)$. The equality for $\spec(H)$ then follows from the well known fact that $\spec(H) = \bigcup_{z \in \mathbb{S}^1} \spec(h(z))$. Moreover, if $E \in \mathbb{C} \setminus \Ff_{}$, then the finite, non-zero zeros of $f^E$ are precisely the non-zero eigenvalues of $\Tt_{\mathrm{red}}^E$. The equivalence follows. 
\end{proof}

\subsection{The asymptotic spectra}
\label{sec-AsymptoticSpectraNonInvertibleCase00V}

This section proves a Widom-type formula involving for the characteristic polynomial of $H_N$ when $T$ or $R$ are not invertible, and uses it to compute the asymptotic spectra of $H_N$. The idea is to introduce a perturbation in $\varepsilon$, then use the Widom-formula for the non-singular case ({\it e.g.\@}  Theorem 31 in \cite{KS} or Proposition 3.2.5 in \cite{Koe}) and finally send $\varepsilon$ back to zero. The Widom-formula for the non-singular case only works however, if the spectrum of $\Tt_{\varepsilon}^E$ is simple. At fixed $E$, this cannot be guaranteed for all $\varepsilon$ in a neighbourhood of zero, even if $E \notin \Ff$. Indeed, it can happen that a double eigenvalue of $\Tt_{\varepsilon}^E$ goes to zero or infinity as $\varepsilon \to 0$. To avoid this, $E$ and $\varepsilon$ are perturbed simultaneously using Lemma \ref{lem-GrowthBehaviourOfEigenvalues}. One obtains the following. 

\begin{proposition}
\label{pro-WidomFormulaNonInvertibleCase00V}
Let $T, R, V \in M_L(\mathbb{C})$ and choose an analytic labeling of the $2L$ zeros of $f^{E}$ at some $E_* \in \mathbb{C} \setminus \Ff_{}$ {\rm (}recall {\rm Definition \ref{def-AnalyticLabelling}.} 
For $E \in \mathbb{C} \setminus \Ff_{}$ and all $N \in \mathbb{N}$ big enough, 
\[
\chi_{H_N}(E) = \sum_{|I| = p} Z_{\mathrm{red}, I}(E)^{N+1} \, q_{\mathrm{red}, I}(E) \;, 
\]
where the sum runs over all subsets $I \subseteq \{ L-q+1, L-q+2, \dots, L+p\}$ of cardinality $p$ and the functions $Z_{\mathrm{red}, I}$ and $q_{\mathrm{red}, I}$ are defined by
\begin{align*}
Z_{\mathrm{red}, I}(E) \coloneqq & \; (-1)^p f_{L+p}(E) \prod_{i \in I} z_i(E) \;, \\ 
q_{\mathrm{red}, I}(E) \coloneqq & \; {\det}_L \biggl( \hspace{-0.05cm} \begin{pmatrix} 0 \\ \one_{L} \end{pmatrix}^{\!\dagger} \big( \Rr_{\mathrm{red},I}^{E} + \Rr_{\mathrm{red},\infty}^{E} \big) \begin{pmatrix} -\one_{L} \\ 0 \end{pmatrix} \hspace{-0.05cm} \biggr) \;. 
\end{align*}
\end{proposition}

\begin{proof}
Note that the set of pairs $(E, \varepsilon) \in \mathbb{C} \times \mathbb{C}^\times$, such that $\Tt^E_{\varepsilon}$ has non-simple spectrum, forms a one complex dimensional subvariety of $\mathbb{C} \times \mathbb{C}^\times$, since it is given by the zeros of the resultant of the characteristic polynimial of $\Tt^E_{\varepsilon}$, which is a Laurent polynomial in $E$ and $\varepsilon$. It follows that for every $E \in \CM \setminus \Ff$ there is a path $\gamma \colon [0,1] \to \mathbb{C}^2$ as in Lemma \ref{lem-GrowthBehaviourOfEigenvalues}, such that $\gamma(0) = (E,0)$ and $\Tt^{E_t}_{\varepsilon_t}$ exists and has simple spectrum for all $t>0$. 

\vspace{.1cm}

Take now $E \in \mathbb{C} \setminus \Ff_{}$ and choose a path $\gamma$ as explained above. Write $H_{N}^\varepsilon$ for the Hamiltonian with the entries $T$ and $R$ replaced by $T_\varepsilon$ and $R_\varepsilon$ respectively. Since the entries of $H_{N}^\varepsilon$ are polynomials in $\varepsilon$ and $\Tt^{E_t}_{\varepsilon_t}$ exists and has simple spectrum for all $t>0$, Widom's formula from \cite{KS,Koe} applies. Hence  
\begin{align*}
\chi_{H_N}(E) 
= & \; \lim_{t \to 0} \chi_{H_{N}^{\varepsilon_t}}(E_t) \\ 
= & \; \lim_{t \to 0} \sum_{\underset{I \subset \{1, \ldots, 2L\}}{|I|=L}} \Bigl( (-1)^L {\det}_L (T_{\varepsilon_t}) \prod_{i \in I} z_i(E_t,\varepsilon_t) \Bigr)^{\! N+1}  
{\det}_L \biggl( \hspace{-0.05cm} \begin{pmatrix} 0 \\ \one_{L} \end{pmatrix}^{\!\dagger} \Rr_I^{E_t, \varepsilon_t} \begin{pmatrix} - \one_{L} \\ 0 \end{pmatrix} \hspace{-0.05cm} \biggr) \;. 
\end{align*}
To evaluate this limit, one would like to apply Lemma \ref{lem-GrowthBehaviourOfEigenvalues}. Note, however, that the labelling at $(E,0)$ is not necessarily by increasing modulus as required by the lemma. The current assumptions only guarantee a labelling by increasing modulus at $(E_*,0)$. However, as both $E$ and $E_*$ are in $\CM \setminus \Ff$, $f^E$ and $f^{E_*}$ are polynomials of degree $L+p$. The set of labels $\{L+p+1, L+p+2, \ldots, 2L\}$ thus refers under both labellings to the same set of zeros $z_i(E) = z_i(E,0)$. Hence the results of Lemma \ref{lem-GrowthBehaviourOfEigenvalues} also apply under the current labelling. 

\vspace{.1cm}

According to Lemma \ref{lem-GrowthBehaviourOfEigenvalues}, the limits of all factors ${\det}_L (T_{\varepsilon_t}) \prod_{i \in I} z_i(E_t,\varepsilon_t)$ in the above sum exist. However, the limits involving the Riesz projections $\Rr_I$ might diverge. Since $E \notin \Ff_{}$, it follows from perturbation theory that the limits that converge are precisely those for which $I \cap \{L+p+1, \ldots, 2L\}$ is either empty or $\{L+p+1, \ldots, 2L\}$ and $I \cap \{1, \ldots, L-q\}$ is either empty or $\{1, \ldots, L-q\}$, {\it i.e.\@}  $I$ contains either all or none of the zeros that diverge as $\varepsilon \to 0$ and $I$ contains either all or none of the zeros that converge to zero as $\varepsilon \to 0$. (Note that on $\mathbb{C} \setminus \Ff_{}$ the amount of zeros $f^{E,\varepsilon}$, that diverge/converge to zero as $\varepsilon \to 0$, is fixed.) Now by Lemma \ref{lem-GrowthBehaviourOfEigenvalues}, the product ${\det}_L (T_{\varepsilon_t}) \prod_{i \in I} z_i(E_t,\varepsilon_t)$ converges to zero as $t \to 0$ for all sets $I$ for which the Riesz projection in the above sum can potentially diverge. Moreover, the Riesz projections have at most an algebraic singularity in $E$ and $\varepsilon$ by analytic perturbation theory. On the other hand, the products ${\det}_L (T_{\varepsilon}) \prod_{i \in I} z_i(E,\varepsilon)$ are algebraic in $E$ and $\varepsilon$, since the $z_i(E,\varepsilon)$ are solutions to an algebraic equation. It follows that for the sets $I$ mentioned before and all $N \in \mathbb{N}$ big enough the factor involving the zeros converges faster to zero than the factor involving the Riesz projection diverges. One concludes that  
\begin{align*}
\chi_{H_N}(E) 
= & \; \hspace{-0.45cm} \sum_{\underset{I \subseteq \{L-q+1, \ldots, L+p\}}{|I|=p}} \hspace{-0.4cm}
\lim_{t \to 0} \, \Bigl( (-1)^L {\det}_L (T_{\varepsilon_t}) \hspace{-0.5cm} \prod_{i \in I  \cup \{L+p+1, \ldots, 2L\}} \hspace{-0.5cm} z_i(E_t, \varepsilon_t) \Bigr)^{\! N+1} \hspace{-0.2cm} \\ 
& \; \cdot {\det}_L \biggl( \hspace{-0.05cm} \begin{pmatrix} 0 \\ \one_{L} \end{pmatrix}^{\!\dagger} \Rr_{I \cup \{L+p+1, \ldots, 2L\}}^{E_t, \varepsilon_t} \begin{pmatrix} - \one_{L} \\ 0 \end{pmatrix} \hspace{-0.05cm} \biggr) \\ 
= & \; \hspace{-0.45cm} \sum_{\underset{I \subseteq \{L-q+1, \ldots, L+p\}}{|I|=p}} \hspace{-0.4cm}
\Bigl( \, \lim_{t \to 0} \, (-1)^{L+p} {\det}_L (T_{\varepsilon_t}) \prod_{i = L+p+1}^{2L} z_i(E_t,\varepsilon_t) \Bigr)^{\! N+1}  \Bigl( (-1)^p \prod_{i \in I} z_i(E) \Bigr)^{\! N+1} \\ 
& \; \cdot {\det}_L \biggl( \hspace{-0.05cm} \begin{pmatrix} 0 \\ \one_{L} \end{pmatrix}^{\!\dagger} \bigl( \Rr_{\mathrm{red},I}^{E} + \Rr_{\mathrm{red},\infty}^{E} \bigr) \begin{pmatrix} - \one_{L} \\ 0 \end{pmatrix} \hspace{-0.05cm} \biggr) \\ 
= & \; \sum_{|I|=p} f_{L+p}(E)^{N+1} \Bigl( (-1)^p \prod_{i \in I} z_i(E) \Bigr)^{\! N+1} q_{\mathrm{red}, I}(E) \\ 
= & \; \sum_{|I|=p} Z_{\mathrm{red}, I}(E)^{N+1} \, q_{\mathrm{red}, I}(E) \;, 
\end{align*}
where in the second equality it was used that the indices $\{L+p+1, \ldots, 2L\}$ on the Riesz projection combine to the summand $\Rr_{\mathrm{red},\infty}^{E}$, and in the third equality we used equation \eqref{equ-fL+p}. 
\end{proof}

The functions $Z_{\mathrm{red}, I}$ and $q_{\mathrm{red}, I}$ above are only defined on $\mathbb{C} \setminus \Ff_{}$ (up to a choice of branch cut). However, one can extend the domains of definition of these functions. 

\begin{lemma}
\label{lem-ReducedHolomAtF}
Choose an analytic labeling of the zeros $z_i(E)$ of $f^E$ at $E_0 \in \mathbb{C}$. Let $I \subset \{L-q+1, \ldots, L+p \}$ be a set of $p$ of these analytic labels and let $E \in \mathbb{C}$ be such that for all $i\in I$ and $j \notin I$ one has $z_i(E) \neq z_j(E)$, $z_i(E) \neq 0$ and $|z_j(E)| < \infty$. If $E \in \mathbb{C} \setminus \Ff_{}$, the functions $Z_{\mathrm{red}, I}$ and $q_{\mathrm{red}, I}$ are holomorphic at $E$ and, if $E \in \Ff_{}$, there exists a holomorphic extension of $Z_{\mathrm{red}, I}$ and $q_{\mathrm{red}, I}$ to a neighbourhood of $E$. 
\end{lemma}
\begin{proof}
Let $I$ and $E_0 \in \CM \setminus \Ff$ be as in the lemma and set $I^c \coloneqq \{1, \ldots, L+p \} \setminus I$. Let $\gamma_{I^c} \subset \mathbb{C}$ be a closed curve with winding number one around 0 and the $z_i(E_0)$ with $i \in \{L-q+1, \ldots, L+p \} \setminus I$ and winding number zero around the $z_i(E_0)$ with $i \in  I$. Note that such a curve exists by the asumptions of the lemma on the zeros $z_i(E_0)$. Write $h_\varepsilon(z) = z T_\varepsilon + V + z^{-1} R_\varepsilon$, {\it i.e.\@}  $h_\varepsilon$ is the symbol of the Toeplitz matrices with $T_\varepsilon$, $V$ and $R_\varepsilon$ on their diagonals. Using equation \eqref{equ-fL+p} -- with the same caveat as in the proof of Proposition \ref{pro-WidomFormulaNonInvertibleCase00V} on the difference in labeling between this lemma and Lemma \ref{lem-GrowthBehaviourOfEigenvalues} -- one finds for all $E$ in a neighbourhood of $E_0$ that 
\begin{align*}
Z_{\mathrm{red}, I}(E) = & \; (-1)^p f_{L+p}(E) \prod_{i \in I} z_i(E) \\ 
= & \; \lim_{t \to 0}\, \exp \Log \Biggl( (-1)^{L+2p} {\det}_L(T_{\varepsilon_t}) \Bigl( \prod_{i>L+p} z_i(E_t, \varepsilon_t) \Bigr) \prod_{i \in I} z_i(E_t, \varepsilon_t) \Biggr) \\ 
= & \; \lim_{t \to 0}\, \exp \Biggl( \oint_{\gamma_{I^c}} \frac{dz}{2\pi \imath \,z} \, \Log \big( {\det}_L(T_{\varepsilon_t}) \prod_{i \in I \text{ or } i>L+p} (z - z_i(E_t, \varepsilon_t) ) \big) \Biggr) \\ 
= & \; \lim_{t \to 0}\, \exp \Biggl( \oint_{\gamma_{I^c}} \frac{dz}{2\pi \imath \,z} \, \Log \big( z^L {\det}_L(h_{\varepsilon_t}(z)-E_t \, \one_L) \prod_{i \notin I \text{ and } i \leq L+p} (z - z_i(E_t, \varepsilon_t ) )^{-1} \big) \Biggr) \\ 
= & \; \lim_{t \to 0}\, \exp \Biggl( \oint_{\gamma_{I^c}} \frac{dz}{2\pi \imath \,z} \, \Log \big( {\det}_L(h_{\varepsilon_t}(z) - E_t \,\one_L) \big) \Biggr. \\
& \; \Biggl. + \oint_{\gamma_{I^c}} \frac{dz}{2\pi \imath \,z} \, \Log \big( z^L \prod_{i \notin I \text{ and } i \leq L+p} (z - z_i(E_t,\varepsilon_t) )^{-1} \big) \Biggr) \\ 
= & \; \lim_{t \to 0}\, \exp \left( \oint_{\gamma_{I^c}} \frac{dz}{2\pi \imath \,z} \, \Log \big({\det}_L (h_{\varepsilon_t}(z) - E_t \,\one_L)\big) \right) \\ 
= & \; \exp \left( \oint_{\gamma_{I^c}} \frac{dz}{2\pi \imath \,z} \, \Log \big({\det}_L (h(z)-E\,\one_L)\big) \right) \;. 
\end{align*}
If $R$ and $T$ are invertible, then using a Schur complement one can easily show, see \cite{KS}, that
\[
\Rr_{I}^{E} = \ointop_{\gamma_{I}} \frac{dz}{2 \pi i} \, 
\begin{pmatrix}
T (h(z) - E \one_L)^{-1} & -z^{-1} T (h(z) - E \one_L)^{-1} R \\ 
z^{-1} (h(z) - E \one_L)^{-1} & z^{-1} \one_L - z^{-2} (h(z) - E \one_L)^{-1} R
\end{pmatrix} 
\]
for all $I$, where $\gamma_I$ is a closed path that has winding number one at all $z_i(E)$ with $i \in I$ and winding number zero at all $z_i(E)$ with $i \notin I$. Take now an analytic labelling at $(E,0)$ w.r.t.\@ $\varepsilon$. It follows that 
\begin{align*}
\Rr_{\mathrm{red},I}^{E} + \Rr_{\mathrm{red},\infty}^{E} 
= & \; \lim_{\varepsilon \to 0}\, \Bigl( \Rr_{I}^{E,\varepsilon} + \Rr_{\{L+p+1, \ldots, 2L\}}^{E,\varepsilon} \Bigr) \\ 
= & \; \lim_{\varepsilon \to 0}\, \Bigl( \one_{2L} - \Rr_{I^c}^{E,\varepsilon} \Bigr) \\ 
= & \; \one_{2L} - \lim_{\varepsilon \to 0}\, \ointop_{\gamma_{I^c}} \frac{dz}{2 \pi i} \, 
\begin{pmatrix}
T_\varepsilon (h_\varepsilon(z) - E \one_L)^{-1} & -z^{-1} T_\varepsilon (h_\varepsilon(z) - E \one_L)^{-1} R_\varepsilon \\ 
z^{-1} (h_\varepsilon(z) - E \one_L)^{-1} & z^{-1} \one_L - z^{-2} (h_\varepsilon(z) - E \one_L)^{-1} R_\varepsilon
\end{pmatrix} \\ 
= & \; \one_{2L} - \ointop_{\gamma_{I^c}} \frac{dz}{2 \pi i} \, 
\begin{pmatrix}
T (h(z) - E \one_L)^{-1} & -z^{-1} T (h(z) - E \one_L)^{-1} R \\ 
z^{-1} (h(z) - E \one_L)^{-1} & z^{-1} \one_L - z^{-2} (h(z) - E \one_L)^{-1} R
\end{pmatrix} \;.
\end{align*}
Since $E \notin \Ff$, the difference between the original labelling and the analytic labelling is a harmless permutation of labels, in which the labels $\{L+p+1, \ldots, 2L\}$ refer the same set of zeros in both cases. The above expression for the Riesz projections thus also holds in the original labelling of the lemma. 

\vspace{.1cm}

Since the labelling of the zeros $z_i(E)$ is analytic, the curves $\gamma_{I^c}$ and $\gamma_{I}$ have the same properties for all energies in a neighbourhood of $E$. The expressions for $Z_{\mathrm{red}, I}(E)$ and $\Rr_{\mathrm{red},I}^{E} + \Rr_{\mathrm{red},\infty}^{E}$, that we just found, thus hold in a neighbourhood of $E$, {\it i.e.\@}  the $\gamma_{I^c}$ and $\gamma_{I}$ can be taken to be independent of the energy in a neighbourhood of $E$. These expressions both also make sense for $E \in \Ff$ and are obvious locally holomorphic in $E$. 
\end{proof}

The asymptotic spectrum will be given as a union of the following two sets.

\begin{definition}
\label{def-LambdaAndFForNonInvertibleCase}
The set $\Lambda_{} = \{ E \in \mathbb{C} \colon |z_L(E)| = |z_{L+1}(E)| \}$ defined in \eqref{eq-LambdaDef} is called the continuous asymptotic spectrum and the set
\begin{align*}
\Gamma_{} \coloneqq  \; \{ E \in \mathbb{C} \setminus \Lambda_{} \colon q_{\mathrm{red},I_{\max}}(E) = 0 \}  
\;,
\qquad
I_{\max} = \{ L+1, \dots, L+p \}
\;,
\end{align*}
is called the discrete asymptotic spectrum. 
\end{definition}

Note that if $T$ and $R$ are invertible, then $p=q=L$ and $\Rr_{\mathrm{red},\infty}^E = 0$ for all $E$, so in this case the sets $\Lambda$ and $\Gamma$ defined here coincide with the sets  $\Lambda$ and $\Gamma$ defined in \cite{KS}. When using an analytic labeling, what $I_{\max}$ is, depends on $E$, but it is constant on the connected components of $\mathbb{C} \setminus \Lambda_{}$, just as in the non-singular case. Moreover,  $Z_{\mathrm{red}, I_{\max}}$ and $q_{\mathrm{red}, I_{\max}}$ extend to and are locally holomorphic on $\mathbb{C} \setminus \Lambda_{}$ by Lemma \ref{lem-ReducedHolomAtF}, since $\Gg \subseteq \Lambda_{}$.

\vspace{.2cm}

The asymptotic spectra of $H_N$ will be determined using results for the non-singular case obtained in \cite{KS}. 
First, one can check that, using Lemma \ref{lem-WindingNumberInTermsOfReducedTransferMatrix}, the proofs of Proposition 17 and Lemma 19 in \cite{KS} carry over to the singular case. Therefore $\Lambda_{}$ is compact and 
\[
\Lambda_{} \subseteq \spec(H^{R}) \,\cap\, \spec(H^{L}) \;, 
\]
where $H^R, H^L \in B(\ell^2(\mathbb{N}, \mathbb{C}^L))$ are the (half-sided) Toeplitz operators with symbols $h(z) = z T + V + z^{-1} R$ and $\widetilde{h}(z) = z R + V + z^{-1} T$ respectively. 
The proofs of Lemmata 20 and 21 of \cite{KS} carry over as long as $z_L(E)$ and $z_{L+1}(E)$ are finite and non-zero. From this it will follow that the isolated points of $\Lambda_{}$ are contained in $\Gg$. 

\begin{proposition}
All isolated points of $\Lambda$ are contained in $\Gg$ and the boundary $\partial \Lambda$ consists of a finite union of analytic curves and isolated points. 
\end{proposition}

\begin{proof}
Take an $E \in \Lambda_{} \setminus \Gg$, then there exist maximal $n, m \in \mathbb{Z}$ such that $f_{L+n}(E) \neq 0$ and $f_{L-m}(E) \neq 0$. Since $E \notin \Gg$, we must have $n, m \geq 0$. If $m=0$, then $|z_L(E)|=0$ and $|z_{L+1}(E)| > 0$, so $E \notin \Lambda_{}$. Similarly one finds that $E \notin \Lambda_{}$, if $n=0$. Hence $n,m>0$ and it follows that $z_L(E)$ and $z_{L+1}(E)$ are finite and non-zero. From Lemma 20 in \cite{KS} it then follows that $E$ is not an isolated point of $\Lambda$, {\it i.e.\@}  all isolated points of $\Lambda$ are contained in $\Gg$. Moreover, Lemma 21 in \cite{KS} shows that $(\partial \Lambda) \setminus \Gg$ consists of a finite union of analytic curves. Since $\Gg$ is finite by Lemma \ref{lem-GtopAndGbotAreFiniteAndGIsFiniteOrEverything}, $\partial \Lambda$ thus is a finite union of analytic curves and isolated points. 
\end{proof}

Finally, one can also give an analogue for the fact that $\partial \Lambda$ attracts eigenvalues of the block Toeplitz matrices $H_N$.

\begin{proposition}
\label{pro-ContinuousSpectrumNonInvertible}
Suppose $\Ff_{}$ is finite. Suppose also that after labeling the $z_i$ by modulus one has $|z_{L-1}(E)| < |z_L(E)| = |z_{L+1}(E)| < |z_{L+2}(E)|$ for all but finitely many $E \in \partial \Lambda$. Write $I_0 = \{L, L+2, \ldots, L+p\}$ and $I_1 = \{L+1, \ldots, L+p\}$. Suppose finally that, for all $E\in \partial \Lambda$ for which the aforementioned condition holds, after choosing an analytic labelling of the $z_i$ at $E$, the functions $q_{\mathrm{red},I_0}$ and $q_{\mathrm{red},I_1}$ are not constantly zero near $E$. 
Then there exists a countable set $Y \subset \mathbb{C}$, whose accumulations points -- if any -- lie in $\Ff_{}$, such that for all $E \in ((\partial \Lambda ) \setminus Y) \cup \Gg$ there are constants $C>0$ and $N_0 \in \mathbb{N}$ such that for all $N \geq N_0$ there is an $\epsilon \in \mathbb{C}$ with $|\epsilon| \leq \frac{C}{N}$ and $E+\epsilon \in \spec(H_N)$. 
\end{proposition}

\begin{proof}
For $E_0 \in \partial \Lambda \setminus \Gg$, clearly $0 < |z_L(E_0)| = |z_{L+1}(E_0)| < \infty$. The proofs of Lemma 43 and Proposition 44 of \cite{KS} then carry over to the singular case and the result follows. Note, however, that there is a mistake in the proof of Proposition 44 of \cite{KS}, which explains why $Y$ is countable rather than finite. See also Remark \ref{rem-CorrectionToKS} below. 

\vspace{.1cm}

For $E_0 \in \Gg$ let us next choose a path $t \mapsto (E_t, \varepsilon_t)$ as in Lemma \ref{lem-GrowthBehaviourOfEigenvalues}.  By analytic perturbation theory $\Rr_{\mathrm{red},I}^{E} + \Rr_{\mathrm{red},\infty}^{E}$, as a function of $E$, has at most an algebraic singularity at $E = E_0$. Hence also the functions $q_{\mathrm{red}, I}$ have at most an algebraic singularity at $E=E_0$. On the other hand, using Lemmata \ref{lem-GrowthBehaviourOfEigenvalues} and \ref{lem-CharacterisationOfG} and equation \eqref{equ-fL+p}, we find for the functions $Z_{\mathrm{red},I}$, with $|I \cup \{L+p+1, \ldots, 2L\}| = L$, that 
\begin{align*}
\lim_{E \to E_0} Z_{\mathrm{red},I}(E) 
= & \; \lim_{E \to E_0} (-1)^p f_{L+p}(E) \prod_{i \in I} z_i(E) \\ 
= & \; \lim_{t \to 0} (-1)^p f_{L+p}(E_t, \varepsilon_t) \prod_{i \in I} z_i(E_t, \varepsilon_t) \\ 
= & \; \lim_{t \to 0} \, (-1)^L {\det}_L(T_{\varepsilon_t}) \hspace{-0.2cm} \prod_{i \in I \cup \{L+p+1, \ldots, 2L\}} \hspace{-0.2cm} z_i(E_t, \varepsilon_t) \\ 
= & \; 0 \;. 
\end{align*}
Here the limit $E\to E_0$ could be switch to the limit in $t\to 0$ because of the continuity of $f_{L+p}$ and the $z_i$.  Since the $z_i$, and thus also the $Z_{\mathrm{red},I}$, are algebraic functions of $E$, it follows that there is an $N_0 \in \mathbb{N}$ such that, for all $N > N_0$,
\[
\chi_{H_N}(E_0) 
= \lim_{E \to E_0} \chi_{H_{N}}(E) 
= \lim_{E \to E_0} \sum_{|I|=p} Z_{\mathrm{red}, I}(E)^N \, q_{\mathrm{red}, I}(E) 
= 0 \;,
\]
so $E_0 \in \spec(H_N)$ for all $N>N_0$. Here the finiteness of $\Ff$ is used to apply Proposition \ref{pro-WidomFormulaNonInvertibleCase00V} in the second equality. 
\end{proof}

\begin{remark}
\label{rem-CorrectionToKS}
In the proof of Proposition 44 in \cite{KS} it is claimed that the functions $q_{I_0}$ and $q_{I_1}$ have only finitely many zeros on $\partial \Lambda \setminus \Ff$ and that the coefficient $n$ in Lemma 43 can be chosen to be $1$ in all but finitely many points of $\partial \Lambda \setminus \Ff$. This is not true. The set of zeros of the functions $q_{I_0}$ and $q_{I_1}$ and the set of points for which one cannot choose $n=1$ in Lemma 43 are in general both countable and, if these sets have accumulation points, then those must lie in $\Ff$. See also Proposition 3.3.12 in \cite{Koe}. 
\end{remark}

Since, for a labelling by modulus of the $z_i$, the function $q_{\mathrm{red}, I_{\max}}$ is locally holomorphic on $\mathbb{C} \setminus \Lambda_{}$, $\Gamma_{}$ consists of isolated points and connected components of $\mathbb{C} \setminus \Lambda_{}$, just as in the non-singular case in \cite{KS}. It can now be proved that $\Gamma_{}$ attracts eigenvalues. 

\begin{proposition}
\label{pro-GammaAttractsEigenvaluesNonInvertrible}
Let $\Ff_{}$ be finite. Order the zeros $z_i(E)$ of $f^E$ by modulus and write $I_{\max} = \{L+1, \ldots, L + p \}$. Assume that $q_{\mathrm{red},I_{\max}}$ is not the zero function on $\mathbb{C} \setminus \Lambda_{}$. Now for all $E_0 \in \mathbb{C} \setminus \Lambda_{}$ and all  $\rho >0$ small enough, there exists an $N_0 \in \mathbb{N}$ such that for all $N > N_0$ 
\[
\sum_{| E - E_0 | < \rho} \alpha_{H_N}(E) = \mathrm{ord}_{q_{\mathrm{red}, I_{\max}}}(E_0) \;, 
\]
where $\alpha_{H_N}(E)$ is the algebraic multiplicity of $E$ as an eigenvalue of $H_N$ and $\mathrm{ord}_{q_{\mathrm{red}, I_{\max}}}(E_0)$ is the order of $E_0$ as a zero of the holomorphic function $q_{\mathrm{red}, I_{\max}}$. 
\end{proposition}
\begin{proof}
Take a path $t \mapsto (E_t, \varepsilon_t)$ as in Lemma \ref{lem-CharacterisationOfG} such that $\Tt^{E_t}_{\varepsilon_t}$ has simple spectrum for all $t>0$. That this is possible, was explained in the proof of Proposition \ref{pro-WidomFormulaNonInvertibleCase00V}. Using \eqref{equ-fL+p}, one obtains 
\[
Z_{\mathrm{red},I_{\max}} (E_0) 
= \lim_{t \to 0} (-1)^p f_{L+p}(E_t, \varepsilon_t) \prod_{i \in I_{\max}} z_i(E_t, \varepsilon_t) 
= \lim_{t \to 0} \, (-1)^L {\det}_L(T_{\varepsilon_t}) \prod_{i > L} z_i(E_t, \varepsilon_t) \;. 
\]
Because $\Gg \subset \Lambda_{}$, the function $Z_{\mathrm{red},I_{\max}}$ thus has no zeros on $\mathbb{C} \setminus \Lambda_{}$ due to Lemma \ref{lem-CharacterisationOfG}. By Lemma \ref{lem-ReducedHolomAtF}, $Z_{\mathrm{red},I_{\max}}$ and $q_{\mathrm{red}, I_{\max}}$ are locally holomorphic on $\mathbb{C} \setminus \Lambda_{}$. The proof of Proposition 39 in \cite{KS} now directly carries over and gives the desired result. 
\end{proof}

Finally, by combining the previous two propositions the asymptotic spectra of $H_N$ can now be computed in the singular case.

\begin{theorem}
\label{the-LimitSpectrumNonInvertible00V}
Suppose $\Ff_{}$ is finite. Suppose also that $|z_{L-1}(E)| < |z_L(E)| = |z_{L+1}(E)| < |z_{L+2}(E)|$ for all but finitely many $E \in \partial \Lambda_{}$, where the zeros $z_i(E)$ are labelled by modulus. Finally, for all $E \in  \partial \Lambda_{} \setminus \Ff_{}$ choose an analytic labeling at $E$ and suppose that $q_{\mathrm{red},I_0}$ and $q_{\mathrm{red},I_1}$ are not identically zero, where $I_0 = \{L, L+2, \ldots, L+p\}$ and $I_1 = \{L+1, \ldots, L+p\}$. Then $\Lambda = \partial \Lambda$, $\Gamma_{}$ is discrete and 
\[
\underset{N \to \infty}{\textnormal{H-lim}} \; \spec(H_N) 
= 
\underset{N \to \infty}{\textnormal{K-lim}} \; \spec(H_N) 
= 
\Lambda_{} \cup \Gamma_{} \;. 
\]
\end{theorem}
\begin{proof}
First notice that the assumption, that $|z_{L-1}(E)| < |z_L(E)| = |z_{L+1}(E)| < |z_{L+2}(E)|$ for all but finitely many $E \in \partial \Lambda_{}$, implies that $\Lambda = \partial \Lambda$. Namely, if not, then one can pick a point $E_0 \in \partial \mathring{\Lambda} \subset \partial \Lambda$, where $\mathring{\Lambda}$ is the interior of $\Lambda$, and there exists an open neighbourhood $U$ of $E_0$ such that $0 \leq |z_{L-1}(E)| < |z_L(E)| = |z_{L+1}(E)| < |z_{L+2}(E)| \leq \infty$ for all $E \in U \cap \mathring{\Lambda}$. Since $U \cap \mathring{\Lambda}$ is open and the functions $z_L$ and $z_{L+1}$ are holomorphic (up to branch cuts) on $(U \cap \mathring{\Lambda}) \setminus \Ff$, it follows that $z_L(E) = c z_{L+1}(E)$ for some $c \in \mathbb{S}^1$ and all $E \in U$. This contradicts the fact that $E_0 \in \partial \Lambda$. 

\vspace{.1cm}

Consider now the function $q_{\mathrm{red},I_1}$, where the labels are coming from an ordering by modulus. Note that it is locally holomorphic on $\mathbb{C} \setminus \Lambda$ by Lemma \ref{lem-ReducedHolomAtF}. Let $X$ be a connected component of $\mathbb{C} \setminus \Lambda$. By construction we must have $q_{\mathrm{red},I_1} |_X =  q_{\mathrm{red},I_1,E_0} |_X$ for all $E_0 \in X$. Now let $E \in \partial X$ be such that $|z_{L-1}(E)| < |z_{L}(E)| = |z_{L+1}(E)| < |z_{L+2}(E)|$, which exists by assumption. For this $E$ one therefore must have $q_{\mathrm{red},I_1,E_0} |_X = q_{\mathrm{red},I_0,E} |_X$ or $q_{\mathrm{red},I_1,E_0} |_X = q_{\mathrm{red},I_1,E} |_X$ for any $E_0 \in X$. By assumption it follows that $q_{\mathrm{red},I_1} = q_{\mathrm{red},\{L+1,\ldots,L+p\}}$ is not the zero function on $\mathbb{C} \setminus \Lambda$. Since $\Gamma$ is its zero set, it follows that $\Gamma$ is discrete. 

\vspace{.1cm}

Recall from Appendix \ref{sec-AppendixNetsOfSets} the definitions of the uniform and partial limit sets. From Proposition \ref{pro-GammaAttractsEigenvaluesNonInvertrible}, it now follows that
\[
\Bigl( \underset{N \to \infty}{\textnormal{u-lim}} \; \spec(H_N) \Bigr) \cap ( \mathbb{C} \setminus \Lambda ) 
= \Bigl( \underset{N \to \infty}{\textnormal{p-lim}} \; \spec(H_N) \Bigr) \cap ( \mathbb{C} \setminus \Lambda ) 
= \Gamma \;. 
\]
Moreover, it follows from Proposition \ref{pro-ContinuousSpectrumNonInvertible} that there is a countable set $Y \subset \mathbb{C}$ with accumulation points in $\Ff$ such that 
\[
( \partial \Lambda \setminus Y ) \cup \Gg \subseteq \underset{N \to \infty}{\textnormal{u-lim}} \; \spec(H_N) \;. 
\] 
Note that $\Lambda = \partial \Lambda$ consists of a finite union of analytic curves and isolated points, where all isolated points of $\Lambda$ are part of $\Gg \subset \Lambda$, and the uniform limit set $\underset{N \to \infty}{\textnormal{u-lim}} \; \spec(H_N)$ is closed by Lemma \ref{lem-UniformAndPartialLimitsAreClosed}. Hence 
\[
\mathrm{closure}\left( ( \partial \Lambda \setminus Y ) \cup \Gg \right) = \Lambda \subseteq \underset{N \to \infty}{\textnormal{u-lim}} \; \spec(H_N) 
\]
and thus 
\[
\Lambda \cup \Gamma 
\subseteq \underset{N \to \infty}{\textnormal{u-lim}} \; \spec(H_N) 
\subseteq \underset{N \to \infty}{\textnormal{p-lim}} \; \spec(H_N) 
\subseteq \Lambda \cup \Gamma \;. 
\]
It follows that the Kuratowski-Painlev\'e limit $\underset{N \to \infty}{\textnormal{K-lim}} \; \spec(H_N)$ exists and is given by  $\Lambda \cup \Gamma$. 

\vspace{.1cm}

To compute the Hausdorff limit, let us view $\ell^2(\{1,\ldots,N\}, \mathbb{C}^L)$ as a subspace of $\ell^2(\mathbb{N}, \mathbb{C}^L)$ by appending zeros to any finite sequence. Write now $\iota_N$ for the corresponding inclusion maps and $H^R \in B(\ell^2(\mathbb{N}, \mathbb{C}^L))$ for the block Toeplitz operator with symbol $h(z) = z T + V + z^{-1} R$. Then
\[
\| H_N \| = \| \iota_N^\dagger H^R \iota_N \| \leq \| H^R \| = \| h \|_\infty \leq \| T \| + \| V \| + \| R \| 
\]
by using the well known fact that the norm of a Toeplitz operator acting on a Hilbert space is given by the norm of its symbol. The sets $\spec(H_N)$ are thus uniformly bounded in $N$. By Lemma \ref{lem-KLim=HLim} it then follows that Hausdorff and Kuratowski-Painlev\'e limit coincide.
\end{proof}

\begin{remark}
\label{rem-HermitianCaseNonInvertibleCase}
If the matrices $H_N$ are Hermitian, then we have $R=T^\dagger$, $V=V^\dagger$ and $\spec(H_N) \subset \mathbb{R}$ for all $N$. For the function $f^{E}$ this implies that 
\begin{align*}
\sum_{n=L-q}^{L+p} f_{n}(E) z^n
= & \; f^E(z)
= \overline{{\det}_L ( (\overline{z})^2 R + z (V - \overline{E} \one_L) + T)} \\ 
= & \; z^{2L} \overline{ f^{\overline{E}} ((\overline{z})^{-1}) }
= z^{2L} \overline{\sum_{n=L-q}^{L+p} f_{n}(\overline{E}) (\overline{z})^{-n}} 
= \sum_{n=L-p}^{L+q} \overline{ f_{2L-n} (\overline{E}) } z^{n} \;, 
\end{align*}
hence $p = q$ and $f_{2L-n}(\overline{E}) = \overline{ f_{n}(E) }$ for all $n$. It follows that if $z \in \mathbb{C}^\times$ is a zero of $f^E$ with $E \in \mathbb{R}$, then $z |z|^{-2}$ is also a zero, {\it i.e.\@}  the zero set of $f^{E}$ is reflection symmetric in $\mathbb{S}^1$. By Lemma \ref{lem-WindingNumberInTermsOfReducedTransferMatrix} it follows that
\begin{align*}
\Lambda_{} 
= & \; \{ E \in \mathbb{R} \colon |z_L(E)| = |z_{L+1}(E)| \} 
= \{ E \in \mathbb{R} \colon |z_i(E)| = 1 \text{ for some } i \} \\ 
= & \; \bigcup_{z \in \mathbb{S}^1} \{ E \in \mathbb{C} \colon f^E(z) = 0 \}
= \spec(H) \;, 
\end{align*}
where $H \in B(\ell^2(\mathbb{Z}, \mathbb{C}^L))$ is the Laurent operator with symbol $h(z) = z T + V + z^{-1} R$. So, under the conditions of Theorem \ref{the-LimitSpectrumNonInvertible00V}, one recovers the familiar result that the asymptotic spectrum of the matrices $H_N$ is given by the band spectrum plus some additional discrete points. 
\end{remark}

\section{Characteristic polynomial via reduced transfer matrix }
\label{sec-CharPol}

This section derives a formula for the characteristic polynomial of $H_N$ in terms of the reduced transfer matrix $\Tt^E_{\mathrm{red}}$. As already mentioned, this motivates the terminology.

\begin{proposition}
\label{pro-CharacteristicPolynomialInTermsOfReducedTransferMatrix}
Fix $T, R, V \in M_L(\mathbb{C})$. If $E \in \mathbb{C} \setminus \Ff_{}$ there exist $E$-dependent matrices $\alpha^E, \beta^E \in \mathrm{Mat}(2L \times p, \mathbb{C})$ such that 
\[
\chi_{H_N}(E) 
= (-1)^{Np} f_{L+p}(E)^N \, {\det}_{p} \Bigl( (\alpha^E)^\dagger \, (\Tt_{\mathrm{red}}^E)^N \beta^E \Bigr) \;.
\]
\end{proposition}

\begin{proof}
There is another convention for the transfer matrix, namely $\widehat{\Tt}^E_{\varepsilon}$ defined by 
\[
\widehat{\Tt}^E_{\varepsilon} 
\coloneqq \mathrm{diag}(T^{-1}_{\varepsilon}, \one_L) \, \Tt^E_{\varepsilon} \, \mathrm{diag}(T_{\varepsilon}, \one_L) 
= \begin{pmatrix} T^{-1}_{\varepsilon} (E \one_L - V) & - T^{-1}_{\varepsilon} R_{\varepsilon} \\ \one_L & 0 \end{pmatrix} \;. 
\]
Using this convention, one can replicate the constructions of the reduced transfer matrix and its associated objects. The objects obtained this way will be distinguished by a circonflexe. Note that the eigenvectors of $\widehat{\Tt}_{\varepsilon}^E$ are given by
\[
\begin{pmatrix} z_i(E,\varepsilon) y_i(E,\varepsilon) \\ y_i(E,\varepsilon) \end{pmatrix} \;, 
\qquad
\text{with } \; y_i(E,\varepsilon) \in \ker ( z_i(E,\varepsilon) T_\varepsilon + V - E \one_L + z_i(E,\varepsilon)^{-1} R_\varepsilon ) \;. 
\]
It follows that $\Ran\bigl(\widehat{\Rr}_{\mathrm{red},\infty}^{E}\bigr) \subseteq \Ran \bigl(\binom{\one_L}{0} \bigr)$, hence
\[
\Ran \biggl(\hspace{-.05cm} \widehat{\Rr}_{\mathrm{red},\infty}^{E} \binom{\one_L}{0} \hspace{-.05cm}\biggr) 
\subseteq \Ran \biggl(\hspace{-.05cm} \binom{\one_L}{0} \hspace{-.05cm}\biggr) 
\qquad \text{and} \qquad 
\Ran \biggl(\hspace{-.05cm} \Big( \one_{2L} - \widehat{\Rr}_{\mathrm{red},\infty}^{E} \Big) \binom{\one_L}{0} \hspace{-.05cm}\biggr) 
\subseteq \Ran \biggl(\hspace{-.05cm} \binom{\one_L}{0} \hspace{-.05cm}\biggr) \;.
\]
Moreover, if $E \in \mathbb{C} \setminus \Ff_{}$, then all non-zero eigenvalues of $\Tt^E_{\mathrm{red}}$ and $\widehat{\Tt}^E_{\mathrm{red}}$ are simple and the algebraic and geometric multiplicities of the eigenvalue zero of $\Tt^E_{\mathrm{red}}$ agree with those of $\widehat{\Tt}^E_{\mathrm{red}}$, by construction. It follows that there is an invertible $E$-dependent matrix $X^E$ such that $\widehat{\Rr}^E_{\mathrm{red}, i} = X^E \Rr^E_{\mathrm{red}, i} (X^E)^{-1}$ for all $i$ and $\widehat{\Rr}^E_{\mathrm{red}, \text{ker}} = X^E \Rr^E_{\mathrm{red}, \text{ker}} (X^E)^{-1}$. 

\vspace{.1cm}

Let now $\phi^E$ and $\phi^{c,E}$ be frames for $\Ran\big(\widehat{\Rr}_{\mathrm{red},\infty}^{E} \binom{\one_L}{0}\big)$ and $\Ran\big( \big( \one_{2L} - \widehat{\Rr}_{\mathrm{red},\infty}^{E} \big) \binom{\one_L}{0}\big)$ seen as subspaces of $\Ran\big(\binom{\one_L}{0}\big)$. Moreover, the associated frames $\phi_{\star}^{E}$ and $\phi_{\star}^{c,E}$ for $\Ran\big( \big(\widehat{\Rr}_{\mathrm{red},\infty}^{E} \big)^\dagger \binom{\one_L}{0}\big)$ and $\Ran\big( \big( \one_{2L} - \widehat{\Rr}_{\mathrm{red},\infty}^{E} \big)^\dagger \binom{\one_L}{0}\big)$ are defined, respectively, through the equation
\[
\begin{pmatrix} \phi_{\star}^{E} & \phi_{\star}^{c,E} \end{pmatrix}^\dagger 
= 
\begin{pmatrix} \phi^{E} & \phi^{c,E} \end{pmatrix}^{-1} \;. 
\]
Now $\binom{\phi^{E}}{0}$ is a frame for $\Ran\big(\widehat{\Rr}_{\mathrm{red},\infty}^{E}\big)$ seen as a subspace of $\mathbb{C}^{2L}$, since $\Ran\big(\widehat{\Rr}_{\mathrm{red},\infty}^{E}\big) \subseteq \Ran\big(\binom{\one_L}{0}\big)$.
Note that $\mathrm{rk}\big(\widehat{\Rr}_{\mathrm{red},\infty}^{E} \binom{\one_L}{0}\big) = \mathrm{rk}\big(\widehat{\Rr}_{\mathrm{red},\infty}^{E}\big) = L-p$, so $\phi^E$ is an $L \times (L-p)$ matrix and $\phi^{c,E}$ is an $L \times p$ matrix. By construction the matrix $( \phi^E \; \phi^{c,E})$ is invertible with inverse $( \phi^E \; \phi^{c,E})^{-1} = ( \phi_{\star}^E \; \phi_{\star}^{c,E})^\dagger$. Combining these facts about the frames one finds, for any $I \subseteq \{ L-q+1, \ldots, L+p \}$ and $E \in \mathbb{C} \setminus \Ff$ and using an labelling by modulus for the zeros, that 
\begin{align*}
{\det}_L & \biggl( \hspace{-0.05cm} \begin{pmatrix} \one_{L} \\ 0 \end{pmatrix}^{\!\dagger} \Bigl( \widehat{\Rr}_{\mathrm{red},I}^{E} + \widehat{\Rr}_{\mathrm{red},\infty}^{E} \Bigr) \begin{pmatrix} \one_{L} \\ 0 \end{pmatrix} \hspace{-0.05cm} \biggr) \\ 
=& \;{\det}_L  \biggl( \hspace{-0.05cm} \begin{pmatrix} \phi^E & \phi^{c,E} \end{pmatrix} \begin{pmatrix} \phi_{\star}^E & \phi_{\star}^{c,E} \\ 0 & 0 \end{pmatrix}^{\!\dagger} \Big( \widehat{\Rr}_{\mathrm{red},I}^{E} + \widehat{\Rr}_{\mathrm{red},\infty}^{E} \Big) \begin{pmatrix} \phi^E & \phi^{c,E} \\ 0 & 0 \end{pmatrix} \begin{pmatrix} \phi^E & \phi^{c,E} \end{pmatrix}^{-1}  \biggr) \\ 
= & \; {\det}_L \biggl( \hspace{-0.05cm} 
\begin{pmatrix} \phi_{\star}^E & \phi_{\star}^{c,E} \\ 0 & 0 \end{pmatrix}^{\!\dagger} 
\widehat{\Rr}_{\mathrm{red},I}^{E} 
\begin{pmatrix} \phi^E & \phi^{c,E} \\ 0 & 0 \end{pmatrix} 
+ 
\begin{pmatrix} \phi_{\star}^E & \phi_{\star}^{c,E} \\ 0 & 0 \end{pmatrix}^{\!\dagger} 
\widehat{\Rr}_{\mathrm{red},\infty}^{E} 
\begin{pmatrix} \phi^E & \phi^{c,E} \\ 0 & 0 \end{pmatrix} 
\hspace{-0.05cm} \biggr) \\ 
= & \; {\det}_L \biggl( \hspace{-0.05cm} 
\begin{pmatrix} \phi_{\star}^E & \phi_{\star}^{c,E} \\ 0 & 0 \end{pmatrix}^{\!\dagger} 
\widehat{\Rr}_{\mathrm{red},I}^{E} 
\begin{pmatrix} 0 & \phi^{c,E} \\ 0 & 0 \end{pmatrix} 
+ 
\begin{pmatrix} \phi_{\star}^E & \phi_{\star}^{c,E} \\ 0 & 0 \end{pmatrix}^{\!\dagger} 
\begin{pmatrix} \phi^E & 0 \\ 0 & 0 \end{pmatrix} 
\hspace{-0.05cm} \biggr) \\ 
= & \; {\det}_L \biggl( \hspace{-0.05cm} 
\begin{pmatrix} \phi_{\star}^E & \phi_{\star}^{c,E} \\ 0 & 0 \end{pmatrix}^{\!\dagger} 
X^E \Rr_{\mathrm{red},I}^{E} (X^E)^{-1} 
\begin{pmatrix} 0 & \phi^{c,E} \\ 0 & 0 \end{pmatrix} 
+ 
\begin{pmatrix} \one_{L-p} & 0 \\ 0 & 0 \end{pmatrix} 
\hspace{-0.05cm} \biggr) \\ 
= & \; {\det}_p \biggl( \hspace{-0.05cm} 
\begin{pmatrix}  \phi_{\star}^{c,E} \\ 0 \end{pmatrix}^{\!\dagger} 
X^E \Rr_{\mathrm{red},I}^{E} (X^E)^{-1} 
\begin{pmatrix} \phi^{c,E} \\ 0 \end{pmatrix} 
\hspace{-0.05cm} \biggr) \\ 
= & \; {\det}_p \Bigl( (\alpha^E)^\dagger \, \Rr_{\mathrm{red},I}^{E} \, \beta^E \Bigr) \;, 
\end{align*}
where
\[
\alpha^E \coloneqq (X^E)^{\dagger} \begin{pmatrix}  \phi_{\star}^{c,E} \\ 0 \end{pmatrix}
\qquad \text{and} \qquad 
\beta^E \coloneqq (X^E)^{-1} \begin{pmatrix}  \phi^{c,E} \\ 0 \end{pmatrix} \;. 
\]
Choose now a path $t \mapsto (E_t, \varepsilon_t)$ as in Lemma \ref{lem-GrowthBehaviourOfEigenvalues}, such that $E_0 = E$ and such that $\Tt^{E_t}_{\varepsilon_t}$ is invertible and has simple spectrum for all $t>0$. Note that such a path exists by the same reasoning as was given in the beginning of the proof of Proposition \ref{pro-WidomFormulaNonInvertibleCase00V}. Let $I \subset \{L-q+1, \dots, L+p\}$ with $|I| = p$ and label the zeros $z_i$ as in Lemma \ref{lem-GrowthBehaviourOfEigenvalues}. Because the $z_i$ are continuous along the path, $\Tt^{E_t}_{\varepsilon_t}$ has simple spectrum for all $t>0$ and $E_0 = E \notin \Ff$, it follows that $\widehat{\Rr}_{\mathrm{red},I}^{E_t, \varepsilon_t}$ and $\widehat{\Rr}_{\mathrm{red},\infty}^{E_t, \varepsilon_t}$ are continuous in $t$. Hence 
\begin{align*}
{\det}_L &\biggl( \hspace{-0.05cm}
\begin{pmatrix} \one_{L} \\ 0 \end{pmatrix}^{\!\dagger} 
\Big( \widehat{\Rr}_{\mathrm{red},I}^{E} + \widehat{\Rr}_{\mathrm{red},\infty}^{E} \Big) 
\begin{pmatrix} \one_{L} \\ 0 \end{pmatrix} 
\hspace{-0.05cm} \biggr) \\ 
= & \; \lim_{t \to 0} \, {\det}_L \biggl( \hspace{-0.05cm} 
\begin{pmatrix} \one_{L} \\ 0 \end{pmatrix}^{\!\dagger} \mathrm{diag}(T_{\varepsilon_t}, \one_L) 
\Big( \widehat{\Rr}_{\mathrm{red},I}^{E_t, \varepsilon_t} + \widehat{\Rr}_{\mathrm{red},\infty}^{E_t, \varepsilon_t} \Big) 
\mathrm{diag}(T_{\varepsilon_t}^{-1}, \one_L) \begin{pmatrix} \one_{L} \\ 0 \end{pmatrix} 
\hspace{-0.05cm} \biggr) \\ 
= & \; \lim_{t \to 0} \, {\det}_L \biggl( \hspace{-0.05cm} 
\begin{pmatrix} \one_{L} \\ 0 \end{pmatrix}^{\!\dagger} 
\Big( \Rr_{\mathrm{red},I}^{E_t, \varepsilon_t} + \Rr_{\mathrm{red},\infty}^{E_t, \varepsilon_t} \Big) 
\begin{pmatrix} \one_{L} \\ 0 \end{pmatrix} 
\hspace{-0.05cm} \biggr) \\ 
= & \; \lim_{t \to 0} \, (-1)^L \, {\det}_L(T_{\varepsilon_t}) \, {\det}_L \biggl( \hspace{-0.05cm} 
\begin{pmatrix} 0 \\ \one_{L} \end{pmatrix}^{\!\dagger} 
\Tt_{\varepsilon_t}^{E_t} \Big( \Rr_{\mathrm{red},I}^{E_t, \varepsilon_t} + \Rr_{\mathrm{red},\infty}^{E_t, \varepsilon_t} \Big) 
\begin{pmatrix} - \one_L \\ 0 \end{pmatrix} 
\hspace{-0.05cm} \biggr) \;. 
\end{align*}
Note that for $t>0$ one can now apply Lemma 32 from \cite{KS}, since $\Tt^{E_t}_{\varepsilon_t}$ is invertible and has simple spectrum. Combining this with equation \eqref{equ-fL+p} gives 
\begin{align*}
{\det}_L &\biggl( \hspace{-0.05cm}
\begin{pmatrix} \one_{L} \\ 0 \end{pmatrix}^{\!\dagger} 
\Big( \widehat{\Rr}_{\mathrm{red},I}^{E} + \widehat{\Rr}_{\mathrm{red},\infty}^{E} \Big) 
\begin{pmatrix} \one_{L} \\ 0 \end{pmatrix} 
\hspace{-0.05cm} \biggr) \\ 
= & \; \lim_{t \to 0} \, (-1)^L \, {\det}_L(T_{\varepsilon_t}) \, {\det}_L \biggl( \hspace{-0.05cm} 
\begin{pmatrix} 0 \\ \one_{L} \end{pmatrix}^{\!\dagger} 
\Tt_{\varepsilon_t}^{E_t} \Big( \Rr_{\mathrm{red},I}^{E_t, \varepsilon_t} + \Rr_{\mathrm{red},\infty}^{E_t, \varepsilon_t} \Big) 
\begin{pmatrix} - \one_L \\ 0 \end{pmatrix} 
\hspace{-0.05cm} \biggr) \\ 
= & \; \lim_{t \to 0} \, (-1)^L \, {\det}_L(T_{\varepsilon_t}) \, 
\Bigl( \,\prod_{i \in I} z_i(E_t, \varepsilon_t)  \Bigr) \Bigl( \prod_{i > L+p} z_i(E_t, \varepsilon_t) \, \Bigr) \\ 
& \; 
\cdot {\det}_L \biggl( \hspace{-0.05cm} 
\begin{pmatrix} 0 \\ \one_{L} \end{pmatrix}^{\!\dagger} 
\Big( \Rr_{\mathrm{red},I}^{E_t, \varepsilon_t} + \Rr_{\mathrm{red},\infty}^{E_t, \varepsilon_t} \Big) 
\begin{pmatrix} - \one_L \\ 0 \end{pmatrix} 
\hspace{-0.05cm} \biggr) \\ 
= & \; (-1)^{L+p} \, f_{L+p}(E) \, 
\Bigl( \,\prod_{i \in I} z_i(E) \Bigr) 
{\det}_L \biggl( \hspace{-0.05cm} 
\begin{pmatrix} 0 \\ \one_{L} \end{pmatrix}^{\!\dagger} 
\Big( \Rr_{\mathrm{red},I}^{E} + \Rr_{\mathrm{red},\infty}^{E} \Big) 
\begin{pmatrix} - \one_L \\ 0 \end{pmatrix} 
\hspace{-0.05cm} \biggr) \\ 
= & \; Z_{\mathrm{red},I}(E) \, q_{\mathrm{red},I}(E) \;. 
\end{align*}
Noting that the ordering of the zeros $z_i$ at $E$ is the same in both derivations above, one can combine them to obtain 
\[
Z_{\mathrm{red},I}(E) \, q_{\mathrm{red},I}(E) 
= {\det}_p \Bigl( (\alpha^E)^\dagger \, \Rr_{\mathrm{red},I}^{E} \, \beta^E \Bigr) 
\]
for all $I \subset \{ L-q+1, \ldots, L+p\}$ with $|I| = p$. Using this, Lemma 32 from \cite{KS} again and the expression for $\chi_{H_N}(E)$ obtained in Proposition \ref{pro-WidomFormulaNonInvertibleCase00V}, one finds for all $E \in \mathbb{C} \setminus \Ff_{}$ that 
\begin{align*}
\chi_{H_N}(E) 
= & \; \sum_{|I|=p} Z_{\mathrm{red},I}(E)^{N+1} q_{\mathrm{red},I}(E) \\ 
= & \; \sum_{|I|=p} Z_{\mathrm{red},I}(E)^{N} {\det}_p \Bigl( (\alpha^E)^\dagger \, \Rr_{\mathrm{red},I}^{E} \, \beta^E \Bigr) \\ 
= & \; (-1)^{Np} f_{L+p}(E)^{N} \sum_{|I|=p} \Bigl( \prod_{i \in I} z_i(E)^N \Bigr) 
{\det}_p \Bigl( (\alpha^E)^\dagger \, \Rr_{\mathrm{red},I}^{E} \, \beta^E \Bigr) \\ 
= & \; (-1)^{Np} f_{L+p}(E)^{N} {\det}_p \Bigl( (\alpha^E)^\dagger \sum_{i=L-q+1}^{L+p} z_i(E)^N \Rr_{\mathrm{red},i}^{E} \, \beta^E \Bigr) \\ 
= & \; (-1)^{Np} f_{L+p}(E)^{N} {\det}_p \Bigl( (\alpha^E)^\dagger \, (\Tt_{\mathrm{red}}^{E})^N  \beta^E \Bigr) \;. 
\qedhere 
\end{align*} 
\end{proof}

The formula for $\chi_{H_N}(E)$ derived in the above proposition shows that $\Tt_{\mathrm{red}}^E$ can be used as the transfer matrix associated to the Hamiltonians $H_N$, provided that the usual boundary conditions are reduced to those determined by the matrices $\alpha^E$ and $\beta^E$ whose images are $p$ instead of $L$-dimensional. It is in this sense that we can view $\Tt_{\mathrm{red}}^E$ as a reduced transfer matrix. Note furthermore that the new, reduced boundary conditions depend on the energy $E$.

\appendix

\section{Appendix: Nets of sets}
\label{sec-AppendixNetsOfSets}

This appendix recalls the definition of and gives some facts about the Kuratowski-Painlev\'e limit and Hausdorff limit of nets of sets. This treatment essentially follows \cite{Bee}. Let $X$ be a Hausdorff topological space and $(A_i)_{i \in I}$ a net of subsets of $X$. Then one says that 
\begin{itemize}
\item $x \in X$ is a limit point of $(A_i)_{i \in I}$ if for every neighbourhood $U$ of $x$ there is an $i \in I$ such that $U$ intersects $A_j$ for all $j \geq i$.

\item $x \in X$ is a cluster point of $(A_i)_{i \in I}$ if for every neighbourhood $U$ of $x$ and every $i \in I$ there is a $j \geq i$ such that $U$ intersects $A_j$.
\end{itemize}
The Kuratowski-Painlev\'e limit of the net $(A_i)_{i \in I}$ is then defined as follows. 
\begin{definition}
Given a net $(A_i)_{i \in I}$ of subsets of a Hausdorff space $X$, its uniform limit set ${\textnormal{u-lim}}_{i\to \infty} \, A_i$ and partial limit set ${\textnormal{p-lim}}_{i \to \infty} \, A_i$ are the sets
\begin{align*}
\underset{i \to \infty}{\textnormal{u-lim}} \, A_i \coloneqq & \; \{ x \in X \colon x \text{ is a limit point of } (A_i)_{i \in I} \} \;, \\ 
\underset{i \to \infty}{\textnormal{p-lim}} \, A_i \coloneqq & \; \{ x \in X \colon x \text{ is a cluster point of } (A_i)_{i \in I} \} \;. 
\end{align*}
One says that $(A_i)_{i \in I}$ converges to a set $A$ in the Kuratowski-Painlev{\'e} sense, which will be denoted by  ${\textnormal{K-lim}}_{i \to \infty} \, A_i = A$, if 
\[
A = \underset{i \to \infty}{\textnormal{u-lim}} \, A_i = \underset{i \to \infty}{\textnormal{p-lim}} \, A_i \;. 
\]
\end{definition}
Note that a net $(A_i)_{i \in I}$ converges to $A$ in the Kuratowski-Painlev{\'e} sense if and only if 
\[
A \subseteq \underset{i \to \infty}{\textnormal{u-lim}} \, A_i
\qquad \text{and} \qquad 
\underset{i \to \infty}{\textnormal{p-lim}} \, A_i \subseteq A \;. 
\]

In this article only sequences of sets are considered. If $X$ is first countable and Hausdorff and $(A_n)_{n \in \mathbb{N}}$ a sequence of subsets these definitions reduce as follows.
\begin{itemize}
\item $x \in \underset{n \to \infty}{\textnormal{u-lim}} \, A_n$ if and only if for each $n \in \mathbb{N}$ there exists an $x_n \in A_n$ such that $x_n \to x$, 

\item $x \in \underset{n \to \infty}{\textnormal{p-lim}} \, A_n$ if and only if there exists a strictly increasing function $\varphi \colon \mathbb{N} \to \mathbb{N}$ such that for all $n \in \mathbb{N}$ there exists an $x_n \in A_{\varphi (n)}$ such that $x_n \to x$. 
\end{itemize}
The uniform limit set thus consists precisely of those points that are limits of sequences $(x_n)_n$ such that $x_n \in A_n$ for all $n$ and the partial limit set consists precisely of those points that are limits of subsequences of that form. A proof for the following statement is given in Proposition 5.2.2 in \cite{Bee}.

\begin{lemma}
\label{lem-UniformAndPartialLimitsAreClosed}
Let $(A_i)_{i \in I}$ be a net of subsets of a Hausdorff space $X$. Then its uniform limit set and partial limit set are closed sets. 
\end{lemma}

Let us now introduce the Hausdorff limit of a net of closed subsets of a metric space. Let $(X, d)$ be a metric space and write $CL(X)$ for the set of closed subsets of $X$. Recall that the distance between a point $x \in X$ and a subset $A \subset X$ is defined by 
\[
d(x, A) \coloneqq \inf_{a \in A} d(x, a) \;. 
\]
The Hausdorff distance between two closed subsets $A, B \in CL(X)$ is now defined by 
\[
d_H(A, B) \coloneqq \sup_{x \in X} | d(x, A) - d(x, B) | = \max \{ \sup_{a \in A} d(a, B) , \sup_{b \in B} d(b, A) \} \;. 
\]
A proof for the second equality can be found in \cite{Bee}. Note that $d_H$ has all the properties of a metric on $CL(X)$ except for the fact that it can also output infinity as a distance. It thus induces a topology on $CL(X)$. 

\begin{definition}
Let $(X, d)$ be a metric space. The topology induced by the Hausdorff distance on $CL(X)$ is called the Hausdorff metric topology. One says that a net $(A_i)_{i \in I}$ of closed subsets of $X$ converges to a set $A \in CL(X)$ in the Hausdorff sense and writes ${\textnormal{H-lim}}_{i \to \infty} \, A_i = A$, if $(A_i)_{i \in I}$ converges to $A$ with respect to the Hausdorff metric topology on $CL(X)$. 
\end{definition}
Note that for $A, B \in CL(X)$ with $d_H(A,B) = \varepsilon$ one has
\[
A \subseteq B_{\varepsilon} \coloneqq \{ x \in X \colon \text{there exists a } b \in B \text{ such that } d(x,b) \leq \varepsilon \} \;. 
\]
Convergence in the Hausdorff sense thus has a nice geometric interpretation. If $(A_i)_{i \in I}$ converges to $A$ in the Hausdorff sense, the sets $A_i$ converge to $A$ in a uniform way. 

\begin{lemma}
\label{lem-KLim=HLim}
Let $(X, d)$ be a compact metric space and $(A_i)_{i \in I} \subseteq CL(X)$ a net. Now $(A_i)_{i \in I}$ converges to $A$ in the Kuratowski-Painlev{\'e} sense if and only if $(A_i)_{i \in I}$ converges to $A$ in the Hausdorff sense. 
\end{lemma}
This follows from {\it e.g.\@} Corollary 5.1.11 and Theorem 5.2.6 in \cite{Bee}.

\section{Appendix: Frames}
\label{sec-AppendixFrames}

Here some basic facts about frames are collected, completing those in \cite{DSW}. 

\begin{definition}
A frame is a bounded injective operator $\Phi \colon \mathfrak{h} \to \mathcal{H}$ with closed range between the Hilbert spaces $\mathfrak{h}$ and $\mathcal{H}$. A frame is normalised if $\Phi^\dagger \Phi = \one_{\mathfrak{h}}$. If $\mathcal{V} \subseteq \mathcal{H}$ is a closed subspace, then a frame $\Phi$ is called a frame for $\mathcal{V}$ if $\Ran(\Phi) = \mathcal{V}$. 
\end{definition}
Note that one can always choose a normalised frame, since $\Phi^\dagger \Phi$ is an invertible positive operator. Note also that, given a closed subspace $\mathcal{V} \subseteq \mathcal{H}$, the inclusion map $\iota_\mathcal{V} \colon \mathcal{V} \to \mathcal{H}$ is always a normalised frame for $\mathcal{V}$.

\vspace{.2cm}

An idempotent $P \in B(\mathcal{H})$ determines two natural closed subspaces $\Ran(P)$ and $\Ran(\one - P)$ of $\mathcal{H}$. Let $\Phi \colon \mathfrak{h} \to \mathcal{H}$ and $\Phi^c \colon \mathfrak{h}^c \to \mathcal{H}$ be frames for $\Ran(P)$ respectively $\Ran(\one - P)$. There are now canonical associated frames $\Phi_\star \colon \mathfrak{h} \to \mathcal{H}$ and $\Phi_\star^c \colon \mathfrak{h}^c \to \mathcal{H}$ given by the equation
$$
\begin{pmatrix} \Phi_\star & \Phi_\star^c \end{pmatrix}^\dagger 
= 
\begin{pmatrix} \Phi & \Phi^c \end{pmatrix}^{-1} \;. 
$$
They are frames for the subspaces
\begin{align*}
\Ran(\Phi_\star) = & \; \Ker(\Phi_\star^\dagger)^\perp = \Ran(\Phi^c)^\perp = \Ran(\one - P)^\perp = \Ran(P^\dagger) \;, \\
\Ran(\Phi_\star^c) = & \; \Ker((\Phi_\star^c)^\dagger)^\perp = \Ran(\Phi)^\perp = \Ran(P)^\perp = \Ran(\one - P^\dagger) \;,
\end{align*}
where the second equality in both lines comes from the fact that
$$
\begin{pmatrix} \Phi_\star & \Phi_\star^c \end{pmatrix}^\dagger \begin{pmatrix} \Phi & \Phi^c \end{pmatrix} 
= 
\begin{pmatrix} \one_{\mathfrak{h}} & 0 \\ 0 & \one_{\mathfrak{h}^c} \end{pmatrix} \;. 
$$
Moreover, since $\Ran(\Phi) = \Ran(P) = \Ker(\one - P)$ and $\Ran(\Phi^c) = \Ran(\one - P) = \Ker(P)$, one has
\begin{align*}
\begin{pmatrix} \Phi_\star & \Phi_\star^c \end{pmatrix}^\dagger P \begin{pmatrix} \Phi & \Phi^c \end{pmatrix} 
= & \; \begin{pmatrix} \Phi_\star & \Phi_\star^c \end{pmatrix}^\dagger \begin{pmatrix} \Phi & 0 \end{pmatrix} 
= \begin{pmatrix} \one_{\mathfrak{h}} & 0 \\ 0 & 0 \end{pmatrix} \;, \\ 
\begin{pmatrix} \Phi_\star & \Phi_\star^c \end{pmatrix}^\dagger (\one - P) \begin{pmatrix} \Phi & \Phi^c \end{pmatrix} 
= & \; \begin{pmatrix} \Phi_\star & \Phi_\star^c \end{pmatrix}^\dagger \begin{pmatrix} 0 & \Phi^c \end{pmatrix} 
= \begin{pmatrix} 0 & 0 \\ 0 & \one_{\mathfrak{h}^c} \end{pmatrix} \;. 
\end{align*}
Furthermore, note that $\Ran(\one - P) \subseteq \Ker(\Phi \Phi_\star^\dagger)$ and $\Ran(P) \subseteq \Ker(\Phi^c (\Phi_\star^c)^\dagger)$, because 
$$
\Phi \Phi_\star^\dagger (\one - P) = \Phi ((\one - P^\dagger) \Phi_\star )^\dagger = 0 
\qquad \text{and} \qquad
\Phi^c (\Phi_\star^c)^\dagger P = \Phi^c (P^\dagger \Phi_\star^c)^\dagger = 0 \;.
$$
Since
$$
\Phi \Phi_\star^\dagger + \Phi^c (\Phi_\star^c)^\dagger 
=  
\begin{pmatrix} \Phi & \Phi^c \end{pmatrix} \begin{pmatrix} \Phi_\star & \Phi_\star^c \end{pmatrix}^\dagger 
= 
\one_{\mathcal{H}} \;, 
$$
it thus follows that
$$
P = \Phi \Phi_\star^\dagger 
\qquad \text{and} \qquad
\one - P = \Phi^c (\Phi_\star^c)^\dagger \;. 
$$
Finally, note that if we pick $\Phi$ and $\Phi^c$ to be normalised, then
$$
\begin{pmatrix} \Phi & \Phi^c \end{pmatrix}^\dagger \begin{pmatrix} \Phi & \Phi^c \end{pmatrix}
=
\begin{pmatrix} \one_{\mathfrak{h}} & X \\ Y & \one_{\mathfrak{h}^c} \end{pmatrix} 
$$
for some generically non-zero operators $X$ and $Y$. Now $P$ is an orthogonal projection if and only if $X = Y = 0$.

\vspace{.2cm}


\end{document}